\documentclass[twocolumn]{aastex701}

\usepackage{amsmath}
\usepackage[bottom]{footmisc}

\def\kpc{{\rm\,kpc}}
\def\pc{{\rm\,pc}}
\def\kms{{\rm\,km\,s^{-1}}}
\def\masyr{{\rm\,mas\,yr^{-1}}}
\newcommand{\degree}{^\circ}
\newcommand{\Gaia}{\textit{Gaia}}

\providecommand{\vra}{\ensuremath{v_{\alpha*}}}
\providecommand{\vdec}{\ensuremath{v_{\delta}}}
\providecommand{\glon}{\ensuremath{l}}
\providecommand{\glat}{\ensuremath{b}}

\submitjournal{AJ}
\shorttitle{\textit{Gaia} DR4 mock catalogue and Priors for Distance and Velocities}
\shortauthors{Malhan \& Bailer-Jones}

\begin{document}

\title{A \textit{Gaia}~DR4 Mock Stellar Catalogue, and\\ Using it for Constructing Distance and Transverse Velocity Priors}

\correspondingauthor{Khyati Malhan}
\email{kmalhan07@gmail.com}

\author[0000-0002-8318-433X]{Khyati Malhan}
\affiliation{Max-Planck-Institut f\"ur Astronomie, K\"onigstuhl 17, D-69117, Heidelberg, Germany}
\email{kmalhan07@gmail.com}
%\nocollaboration{1}

\author[]{Coryn A.L. Bailer-Jones}
\affiliation{Max-Planck-Institut f\"ur Astronomie, K\"onigstuhl 17, D-69117, Heidelberg, Germany}
\email{bailer-jones@mpia.de}
%\nocollaboration{1}

\begin{abstract}

We present a new realistic \textit{Gaia} DR4 mock stellar catalogue, which we make publicly available at GAVO (\url{https://dc.g-vo.org/GaiaDR4mock}). The catalogue is generated using the \texttt{galaxia} code together with the Besan\c{c}on Galactic model and the PARSEC stellar evolutionary tracks. This mock contains $\sim 1.8$ billion stars, consistent with the source count in the real \textit{Gaia} DR4 gaia-source catalogue, and each star possesses simulated \textit{Gaia}-observed parameters including full 6D phase-space information, photometry, metallicity, age, and extinction, along with many derived dynamical parameters. We further use this mock catalogue to construct all-sky distance and transverse velocity priors, which are also available online (\url{https://www.mpia.de/home/bailer-jones/gdr4_mock.html}). These priors are used in an upcoming study to compute geometric and kinegeometric distances to Gaia stars using the real \textit{Gaia} DR4 data. 

\end{abstract}


%-------------------------------------------
%-------------------------------------------
%-------------------------------------------
%-------------------------------------------
\section{Introduction}\label{sec:introduction}

\begin{figure*}[!ht]
\centering
\includegraphics[width=\textwidth]{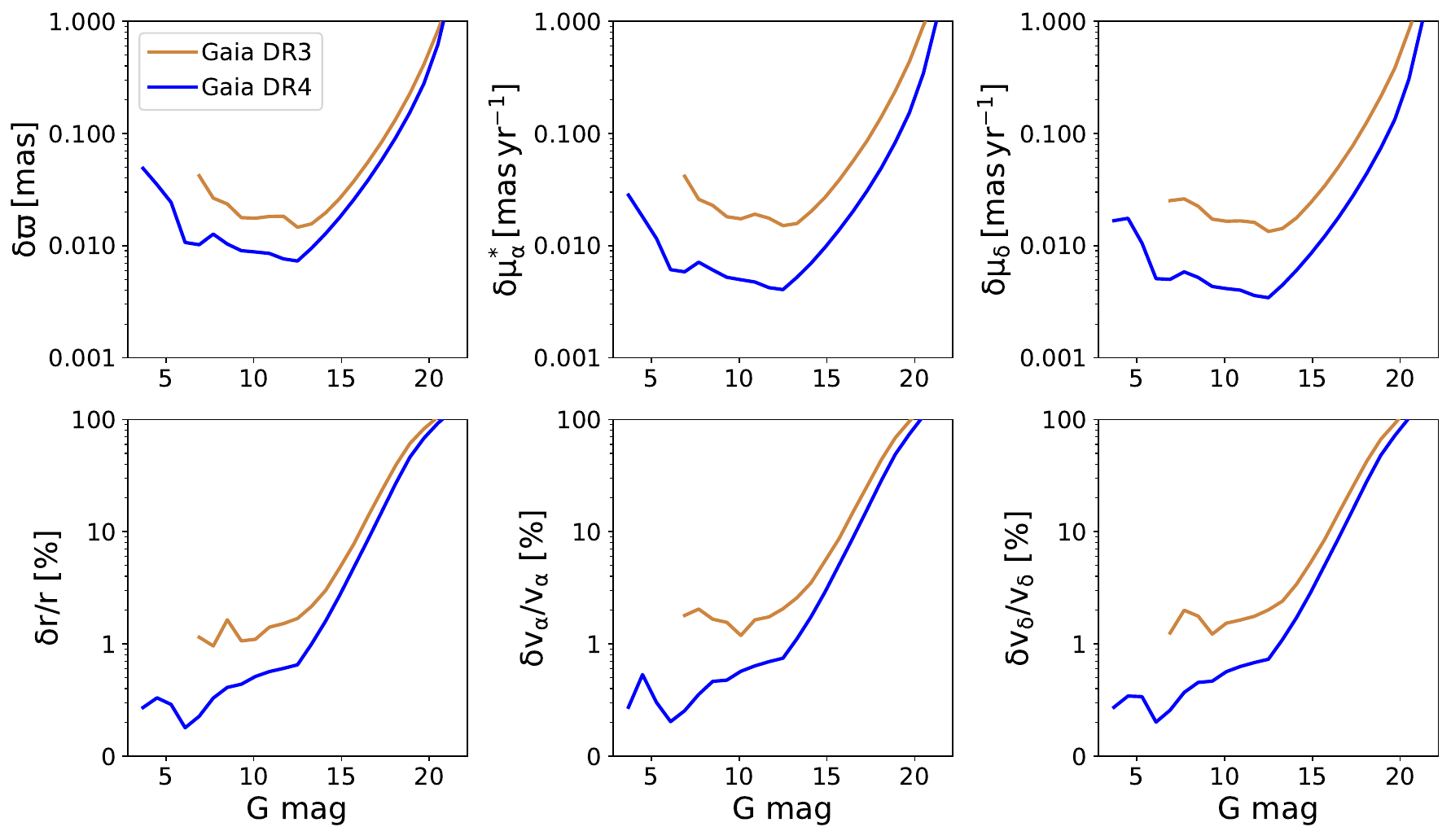}
\caption{
Comparison between uncertainties in real \Gaia~DR3 and DR4 datasets. The top panels show the uncertainties in parallax and the two components of proper motions; these values are taken directly from the datasets. The bottom panels show our derived fractional uncertainties: in distance $r$ (where we use $r=1/\varpi$) and in two components of transverse velocities (where we use $r=1/\varpi$ as the definition of distance. %\Km{Compare with slide 8 plot of \url{https://zenodo.org/records/21035365}}
}
\label{fig:01}
\end{figure*}
Just over a century ago, Shapley and Curtis engaged in what later became known as the ``Great Debate’’, a landmark public discussion about the structure and size of the Milky Way and the Universe as a whole \citep[see e.g.,][]{2011Obs...131..394N}. The issue remained unresolved at the time, largely because the astronomical community lacked the means to measure precise distances to stars and other objects. A hundred years on, tremendous progress has been made in astronomical instruments and methods, but measuring precise stellar distances still remains one of the central challenges of modern astronomy.

\Gaia\ has dramatically advanced our ability to infer distances in the Milky Way, as it provides precise parallaxes for over a billion stars \citep[][]{2016A&A...595A...1G, 2018A&A...616A...2L}. The key advantage of parallax is that it is one of the few distance measures that does not rely on assumptions about the intrinsic properties of the observed object, making it a fundamental anchor. Parallax can in principle be inverted to obtain a heliocentric distance ($r = 1/ \varpi$), but this relation only works well when the measurement error is zero or very small. In reality, a significant fraction of \Gaia\ stars possess non-negligible parallax errors. For example, in \Gaia~DR2, DR3, as well as in DR4 \citep[][]{2018A&A...616A...1G, 2018A&A...616A...2L, 2021A&A...649A...2L, 2026arXiv261203167H}, $25\%$ of stars have negative parallaxes and a whopping $\gtrsim 75\%$ of stars  have parallax uncertainties exceeding $33\%$, making a parallax inversion unreliable for the vast majority of stars. Determining the distance given a parallax hence becomes an inference problem \citep[][]{2015PASP..127..994B, 2018A&A...616A...9L}. 

Purely geometric distances can be inferred in a Bayesian approach using only the parallax and a weak distance prior (derived from a Galaxy model) that varies as a function of sky position \citep[][Paper~I, II, III, IV, and V]{2015PASP..127..994B, 2016ApJ...832..137A, 2016ApJ...833..119A, 2018AJ....156...58B, 2021AJ....161..147B}. Such distances are independent of assumptions about the physical properties of, or interstellar extinction towards, individual stars, although these unavoidably come into play during the construction of priors using the Galaxy model. 
\cite{2018AJ....156...58B} constructed a distance prior using a \Gaia~DR2 mock catalogue \citep{2018PASP..130g4101R}, and then computed geometric distances from the real \Gaia~DR2 data. However, the accuracy of geometric distances degrades rapidly with distance, since distant/faint stars have increasingly large parallax uncertainties and decreasing parallaxes.

This motivates the idea of ``kinegeometric'' distances \citep[][Paper~VI]{2023AJ....166..269B} -- distances estimated by combining parallaxes with proper motions, since proper motions contain some  distance information. The idea is that distance and proper motion are related as $v = k \mu r$, where $v$ is the transverse velocity, $\mu$ is the proper motion, and $k=4.74\kms/ \masyr \kpc$ is the conversion factor. Assuming stars have a limited range of plausible transverse velocities, a measurement of the proper motion puts a constraint on the plausible distance. A velocity prior quantifies what we mean by ``plausible'' and inference delivers a posterior over distance. \cite{2023AJ....166..269B} computed kinegeometric distances (and transverse velocities) of a random subset of stars from the \Gaia~DR3 catalogue \citep{2023A&A...674A...1G}, wherein priors were constructed using a \Gaia~DR3 mock catalogue \citep{2020PASP..132g4501R}. 

Several other studies have used a range of approaches to estimate distances from various combinations of \Gaia\ measurements, such as parallaxes, photometry, and/or BP/RP spectra \citep[e.g., ][]{2020A&A...638A..76Q, 2021AJ....161..147B, 2022A&A...662A.125F, 2023MNRAS.524.1855Z, 2023A&A...674A..27A}.

\begin{figure*}[t]
\centering
\includegraphics[width=\textwidth]{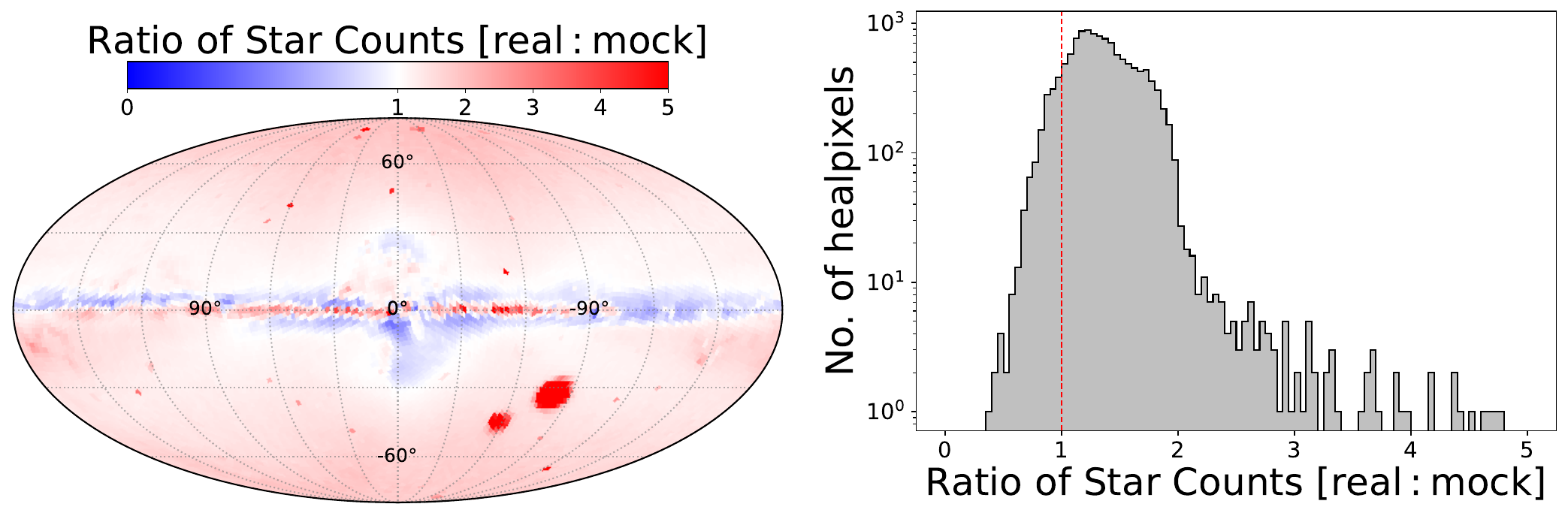}
\caption{
Comparison between the number of stars in the \Gaia~DR4 real catalogue and our mock catalogue. The left panel shows the ratio of the star counts per healpixel, and the right panel shows the distribution of these ratios across all the healpixels. The sky plot, like all sky plots in this article, is a Mollweide projection in Galactic coordinates with East increasing to the left.
}
\label{fig:02}
\end{figure*}
The recently published \textit{Gaia}~DR4 catalogue, in particular the gaia\_source table \citep[e.g.,][]{2026arXiv261203167H}, provides significantly improved parallaxes and proper motions relative to the precursor DR3, as can be seen in Fig.~\ref{fig:01}. For example, at $G \sim 14$, the parallax and 2D proper motion uncertainties have reduced by factors of $\sqrt{2}$ and $(2\sqrt{2})^2$, respectively. However, simply inverting the parallax still yields large distance uncertainties, especially for fainter stars. Broadly, $64\%$, $50\%$, and $38\%$ of stars have fractional distance errors $>10\%$, $>30\%$, and $>50\%$, respectively; for comparison, in \Gaia~DR3, the corresponding star fractions were $70\%$, $56\%$, and $43\%$. Consequently, transverse velocities (obtained from these parallax-inverted distances) also possess large uncertainties: $63\%$, $47\%$, and $34\%$ of stars have total transverse velocity errors $>10\%$, $>30\%$, and $>50\%$, respectively; in \Gaia~DR3, the corresponding star fractions were $69\%$, $53\%$, and $39\%$. 

This illustrates that although \Gaia~DR4 provides an improvement in astrometric precision compared to DR3, large distance and velocity errors remain pervasive for the majority of stars. This motivates the need to once again estimate Bayesian distances and transverse velocities.

In this paper, we address the first two parts of the inference problem, namely the generation of a \Gaia~DR4 mock catalogue and its use to construct distance and transverse velocity priors. We use these priors to compute new geometric and kinegeometric distances from the real \Gaia~DR4 catalogue in an upcoming paper (Bailer-Jones \& Malhan, in preparation).

The present paper is arranged as follows. Sec.~\ref{sec:GaiaDR4_mock_catalogue} describes the new \Gaia~DR4 mock stellar catalogue, Sec.~\ref{sec:distance_prior} details the distance prior model, Sec.~\ref{sec:velocity_prior} details the velocity prior model, and we conclude in Sec.~\ref{sec:summary}.

%-------------------------------------------
%-------------------------------------------
%-------------------------------------------
%-------------------------------------------
\section{Gaia~DR4 Mock Stellar Catalogue}\label{sec:GaiaDR4_mock_catalogue}

\begin{figure*}[!ht]
\centering
\includegraphics[width=0.90\textwidth]{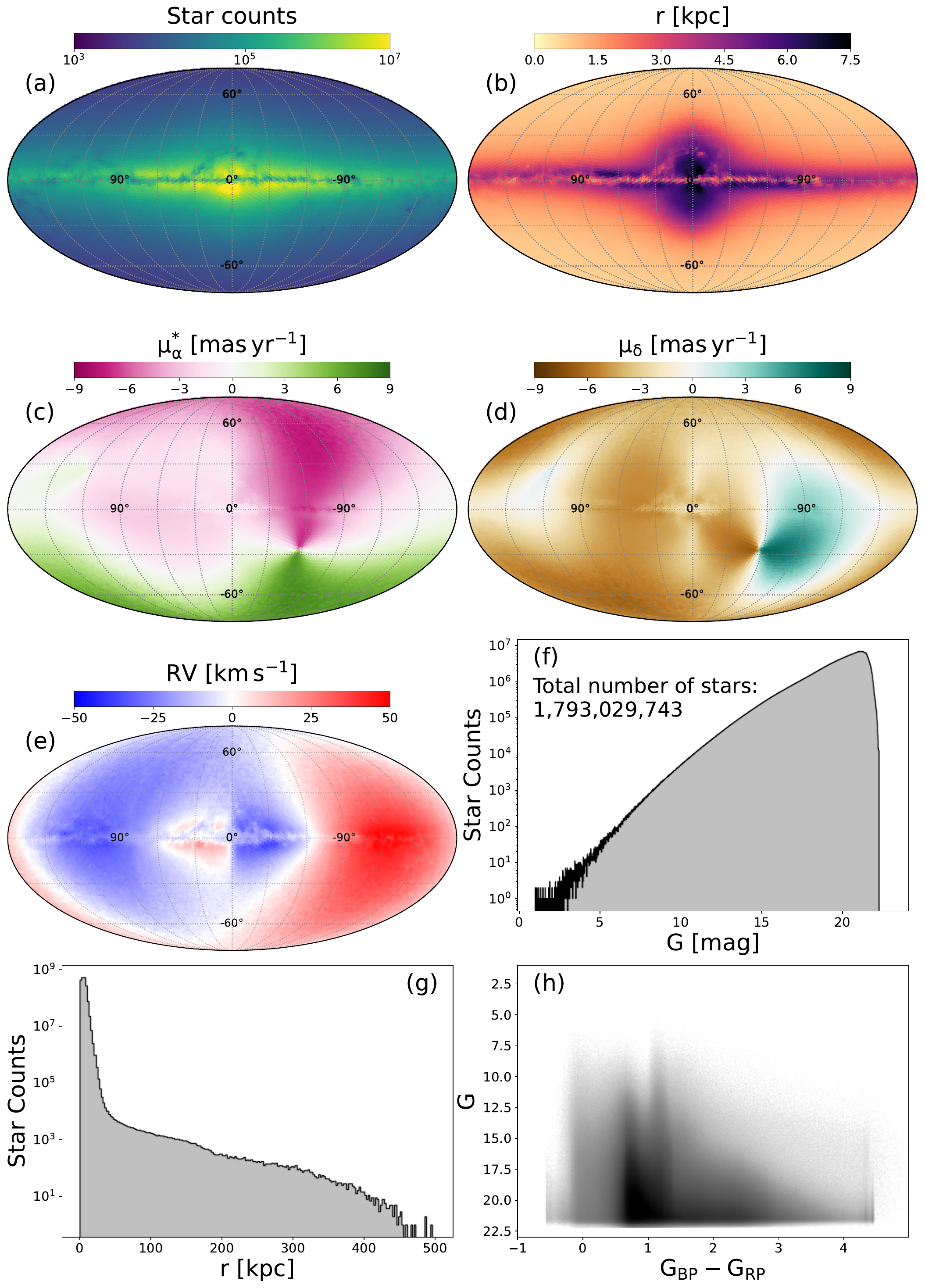}
\caption{
The \textit{Gaia}~DR4 mock stellar catalogue in \Gaia-observed coordinates. Panels $(a)-(e)$ colour code each healpixel by the median value of \textbf{(a)} star counts, \textbf{(b)} heliocentric distance $r$, \textbf{(c)} proper motion along right ascension, \textbf{(d)} proper motion along declination, and \textbf{(e)} heliocentric radial velocity. Panels \textbf{(f)} and \textbf{(g)} show distribution function of stars in $G$ and $r$. Panel \textbf{(h)} is the colour--apparent magnitude distribution, where darker regions represent higher number of stars on a log scale.
}
\label{fig:03}
\end{figure*}
\begin{figure*}[!ht]
\centering
\includegraphics[width=\textwidth]{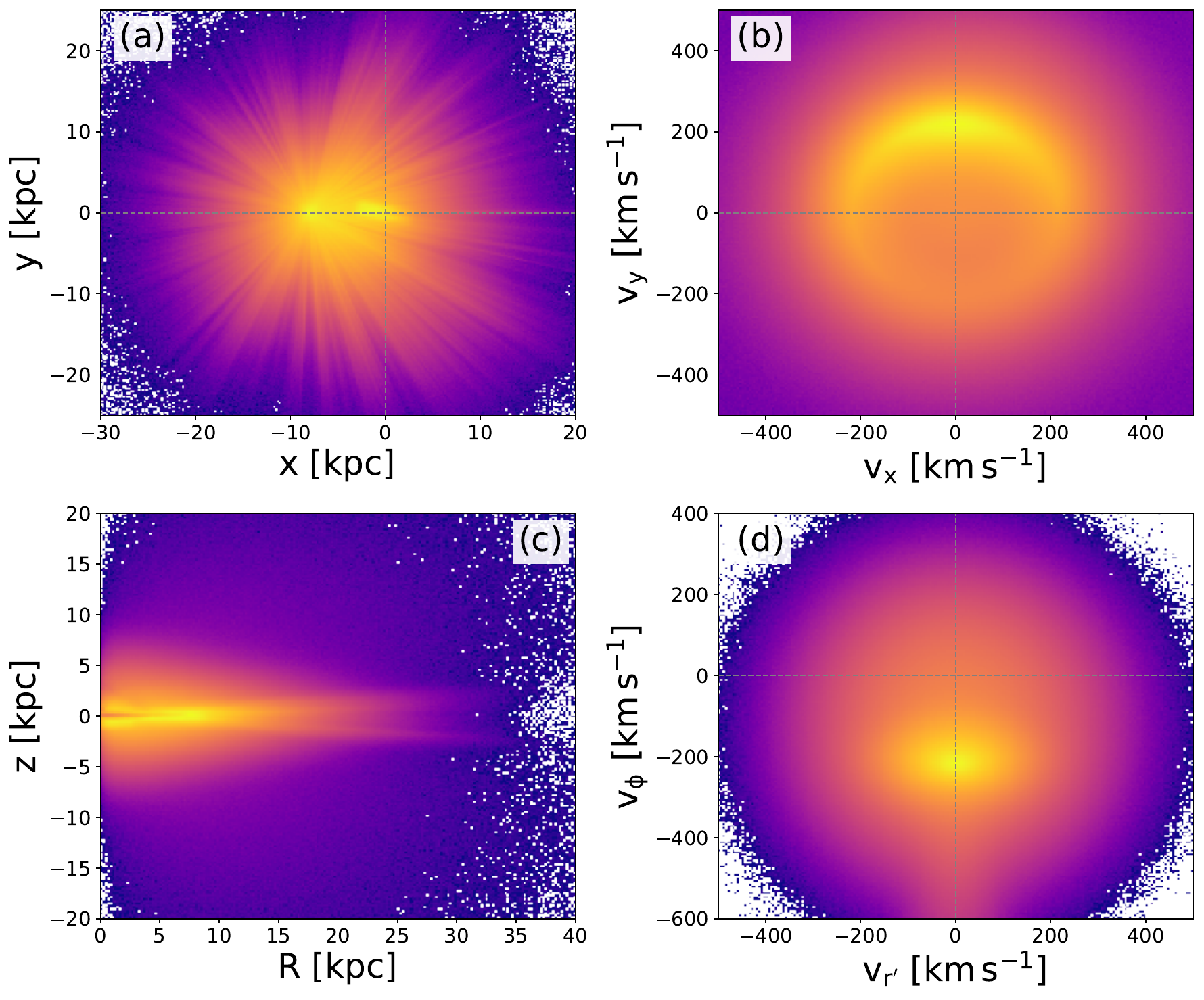}
\caption{
The \textit{Gaia}~DR4 mock stellar catalogue shown in Galactocentric coordinate system. Panels \textbf{(a)} and \textbf{(b)} show distribution of stars in Galactocentric Cartesian coordinates $\rm{x-y}$ and velocities $\rm{v_x-v_y}$, respectively, \textbf{(c)} shows Galactocentric cylindrical coordinates $\rm{R-z}$, and \textbf{(d)} shows Galactocentric spherical velocities $\rm{v_{r^\prime}-v_\phi}$. In all the panels, brighter regions represent higher number of stars.
}
\label{fig:04}
\end{figure*}
In this section we describe our procedure to generate the \Gaia~DR4 mock stellar catalogue. At the outset we highlight that our overall procedure is similar to that of \cite{2020PASP..132g4501R} who produced DR3 mock catalogue, except that here we implement a few minor changes more suited for our purposes.

We sample mock stars using \texttt{galaxia} code \citep[version~0.8.1,][]{2011ApJ...730....3S}, implementing the Besan\c{c}on Galactic model \citep[][]{2003A&A...409..523R} and PARSEC stellar evolutionary tracks \citep[][]{2012MNRAS.427..127B, 2017ApJ...835...77M}. The sampled Galactic components include thin disks (along with the warping and flaring), thick disk, bulge, bar, and stellar halo; the details of these components are provided in \cite{2020PASP..132g4501R}. 

The mock catalogue is generated as follows. We sample stars independently in each of the $12\,288$ equal-area level 5 healpixels, which together cover the entire sky, where each pixel has an area of $3.36~\deg^2$ \citep{2005ApJ...622..759G}. We use the  nested healpixel scheme in equatorial coordinates. The reason for tessellating the sky into these small-sized healpixels is to later compute priors that vary smoothly across the sky (see Sec.~\ref{sec:distance_prior}). 

For every mock star, the above \texttt{galaxia} setup generates several parameters including Galactic sky position ($\ell, b$), heliocentric distance ($r$), heliocentric Galactic velocities, absolute magnitudes, and line-of-sight extinction, among others. We transform velocities and magnitudes into \Gaia-observed quantities, which is useful both for the purpose of producing a \Gaia-like mock catalogue and to construct our prior models in the same observable coordinate system. To this end, velocities are transformed into \Gaia's frame using the same values for the Sun's Galactocentric position and velocity as used internally by \texttt{galaxia}, namely $(R_\odot, z_\odot) = (8\kpc, 0.015\pc)$ and $(v_{\rm x, \odot}, v_{\rm y, \odot}, v_{\rm z, \odot}) = (11.1, 239.08, 7.25)\kms$ \citep{1993ARA&A..31..345R, 2010MNRAS.403.1829S, 2011ApJ...730....3S}. For magnitudes, we first transform them from absolute to apparent values using the relation $m = M + \mu + 2.74 \times E(B-V)$, where absolute magnitude $M$ and extinction $E(B-V)$ are provided by \texttt{galaxia}, $\mu=5\,\rm{log}_{10} (r/10pc)$ is the distance modulus, and the extinction coefficient for the $G$-band, $A_{\rm G}/E(B-V)=2.74$, is motivated from \cite{2018MNRAS.479L.102C}. While the extinction value actually varies as a function of sky position, magnitude, and colour, this is a reasonable global estimate, and similar to the commonly used value range of about $2.7$ to $3.1$. Note that our resulting magnitudes follow \Gaia~DR3, and not DR4, calibration, as the latest PARSEC tracks provide photometry calibrated to \Gaia~DR3. We find that on average $G_{\rm DR4} = G_{\rm DR3} + 0.02$, so we use this to transform the apparent $G$ magnitude from DR3 to DR4. (We did not modify $G_{\rm BP}$ and $G_{\rm RP}$.) Furthermore, in each healpixel, we retain only those stars that are brighter than $G < G_{\rm limit}$, where $G_{\rm limit}$ is computed for each healpixel using the real \Gaia~DR4 data. We define this limit as the $99.8\%$ quantile of the cummulative distribution of $G$ magnitude in real \Gaia~DR4 data in that healpixel.
This limit varies between 21.04 and 22.08\,mag across the sky.

This resulting mock catalogue contains a total of $1\,793\,029\,743$ stars. In comparison, the real \Gaia~DR4 {\tt gaia\_source} catalogue contains $1\,852\,748\,614$ stars with a valid (non-null) parallax down to same per-healpixel magnitude limit.  Fig.~\ref{fig:02} shows a sky map of the ratio of stellar counts between the mock and real \Gaia~DR4 catalogues; for the real catalogue, the stellar count in a given healpixel is $0.998$ times the number of sources with a valid (non-null) parallax\footnote{A like-for-like comparison of star counts between the mock and real catalogues is not straightforward, because unlike the mock catalogue, the real catalogue contains sources with missing parallaxes, spurious detections, and non-stellar objects.}. The ratio varies across the sky, revealing several noticeable features. Red-colored regions, especially those healpixels where the real \textit{Gaia}~DR4 catalogue contains twice or more times as many stars as the mock catalogue, correspond to star clusters -- open clusters in the disk and globular clusters in the halo \citep[e.g.,][]{2026arXiv261203738G} -- as well as the Magellanic Clouds \citep[e.g.,][]{gaiacollaboration2026gaiadatarelease4, 2026arXiv261204025G}, none of which are included in our mock catalogue. An almost continuous blue-coloured band is visible along the Galactic disk, corresponding to regions where the mock catalogue contains more stars than the real \textit{Gaia}~DR4 catalogue. This may arise from differences in the extinction in the lower-latitude regions between the mock and real catalogues.

Fig.~\ref{fig:03} provides an overview of the mock catalogue in the \Gaia-observed coordinate system. Panel (a) clearly shows the bulge, the disk, and the halo. Overall, these Galactic maps and distributions are qualitatively consistent with those maps produced using real \Gaia\ data -- for example, compare our Fig.~\ref{fig:03} with Fig~4, 6, 5 of \cite{2020PASP..132g4501R}, Fig.~8 of \cite{2026arXiv261205093S} (we plot radial velocities using only the bright $G<15$ stars for a fair comparison), and Fig.~4 of \cite{2018PASP..130g4101R}. 

In panel (b), the median $r$, on average, is larger at low Galactic latitudes and smaller at high Galactic latitudes. While this may seem counter-intuitive, it happens because: (a) \Gaia\ can observe stars deep into the Galactic disk despite extinction, and (b) at high Galactic latitudes, the density of stars drops rapidly with increasing distance, so the mean distance is small \citep[see e.g., ][]{2018AJ....156...58B}. In panel (e), the central region of the Galaxy shows bimodality in radial velocity distribution, resulting due to the rotating bar. 

Fig.~\ref{fig:04} summarizes the mock catalogue in Galactocentric coordinates. Panels (a) and (c) clearly show the disk (including its flaring), the bar, and the halo components. Panel (b) shows velocities in Cartesian coordinates, where the ring structure of radius $\sim200\kms$ arises because most stars in the catalogue follow prograde disk orbits with velocity magnitudes of $\sim200\kms$. The higher density at $(\rm{v_x, v_y})\sim(0, 200)\kms$ arises because many stars are quite close to the Sun and so share very similar velocity vectors to the Sun. Panel (d) shows velocities in spherical coordinates. 

The resulting mock catalogue, along with its accompanying readme file, is publicly available at GAVO\footnote{Steps to download the catalogue from GAVO are provided at \url{https://github.com/kmalhan07/2026_GaiaDR4_Mock_and_Priors_Distance_Velocity}.}. The full catalogue has a size of $420$~GB. Each star possesses 39 parameters, including the ones described above, as well as metallicity, and other parameters.

%-------------------------------------------
%-------------------------------------------
%-------------------------------------------
%-------------------------------------------
\section{Constructing the Distance Priors from the Gaia~DR4 Mock Catalogue}\label{sec:distance_prior}

\begin{figure}[!ht]
\centering
\hbox{
\includegraphics[width=\columnwidth]{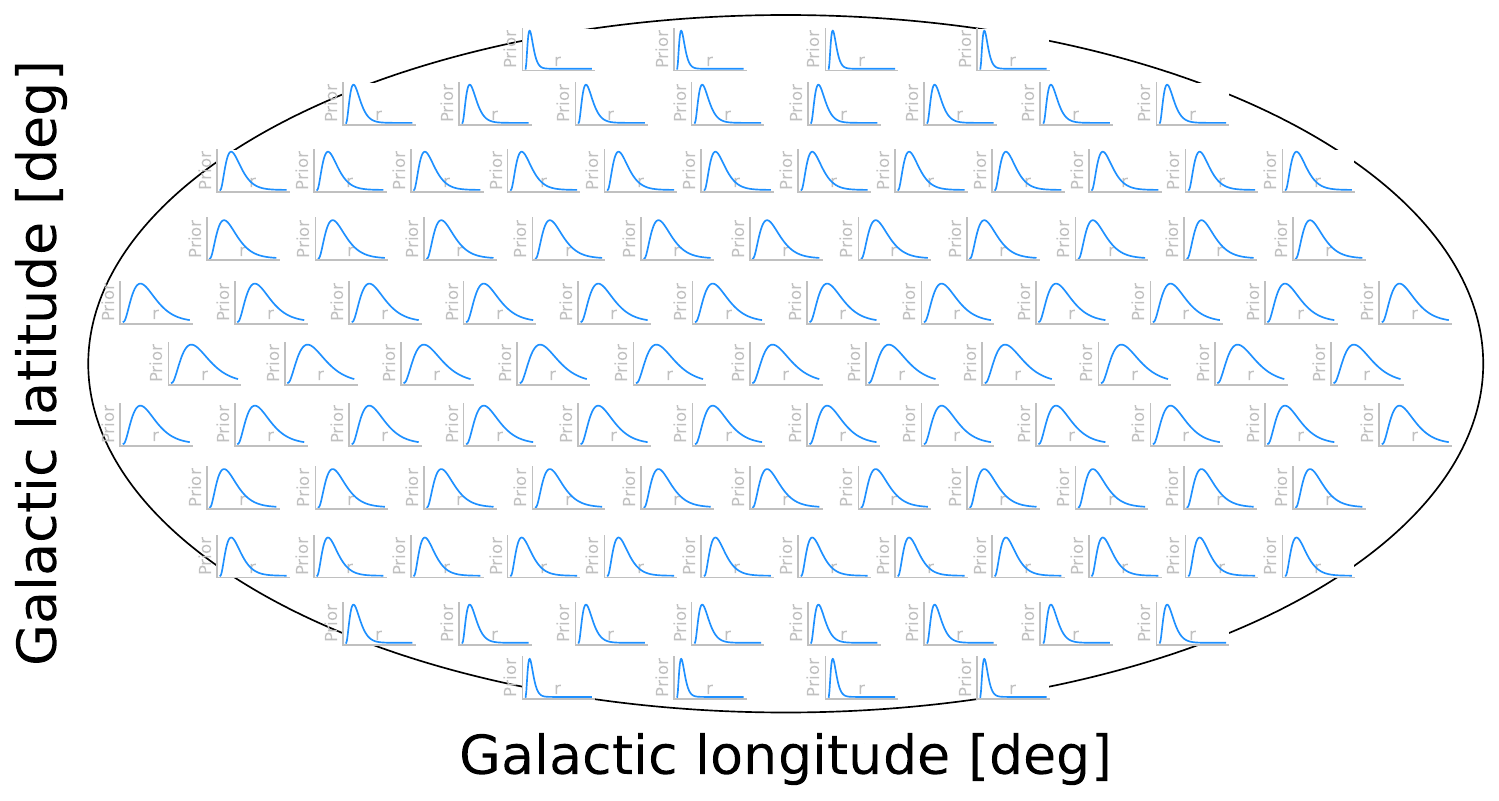}
}
\caption{
Schematic diagram showing that we construct distance priors independently for each healpixel, that eventually results in a prior that varies smoothly across the sky.
}
\label{fig:05}
\end{figure}
\begin{figure*}[!ht]
\centering
\includegraphics[width=\textwidth]{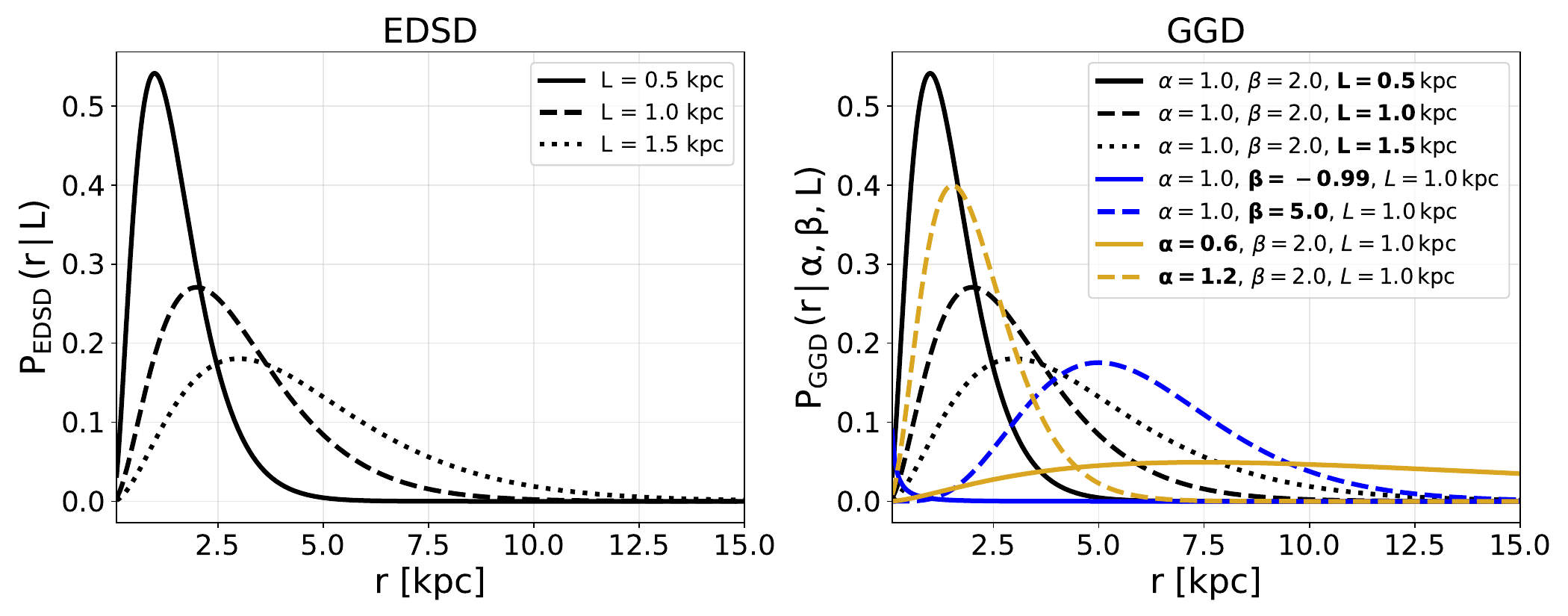}
\caption{
Illustration of the two models used to construct distance priors, namely the EDSD (left panel) and GGD (right panel), shown for representative parameter values.
}
\label{fig:06}
\end{figure*}
\begin{figure*}[!ht]
\centering
\includegraphics[width=\textwidth]{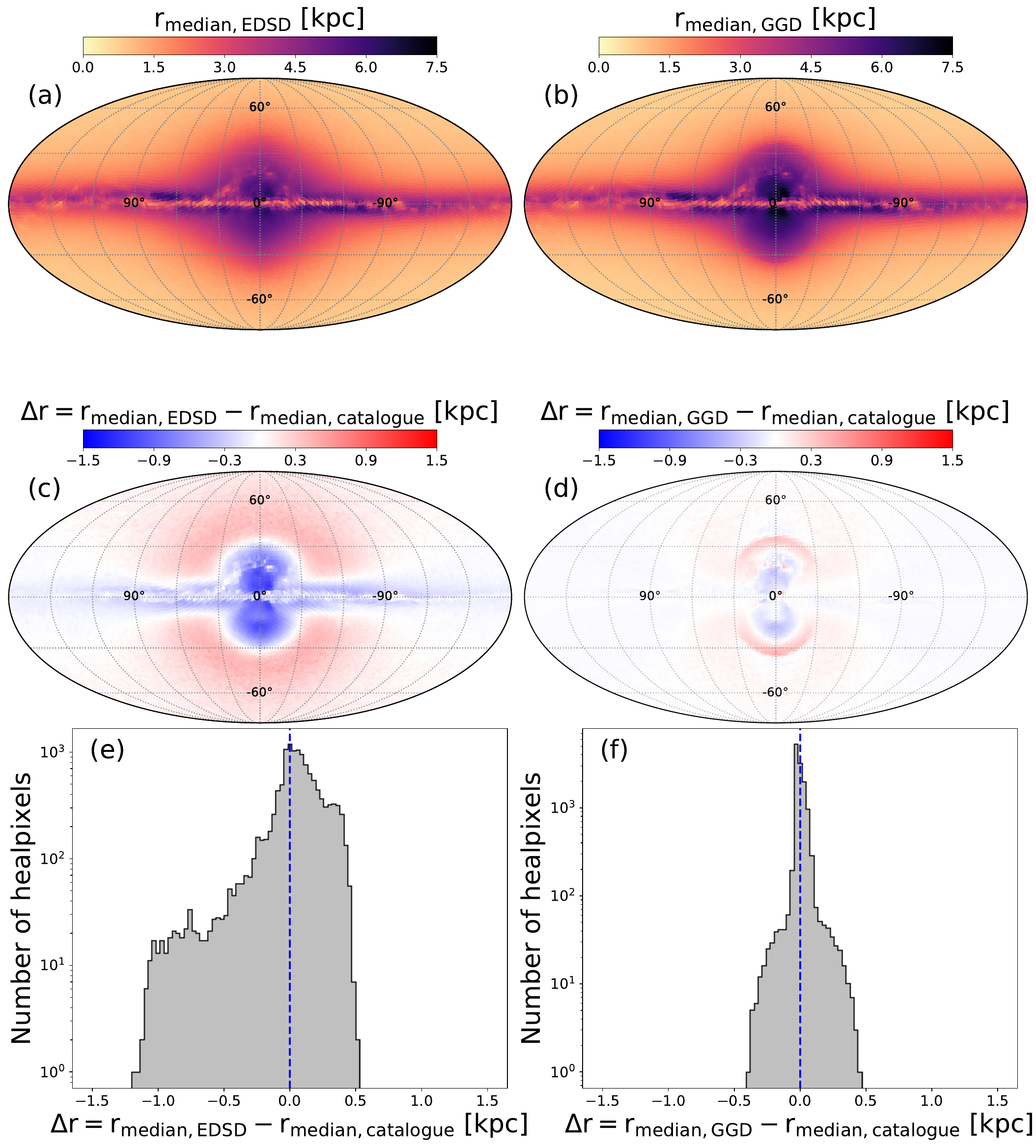}
\caption{
Comparison of the EDSD (left column) and GGD (right column) models fitted to the mock catalogue with the catalogue distance distribution over the full sky (pre-smoothened version). \textbf{Top panels:} Sky maps in Galactic coordinates where each healpixel is colour-coded by the median distance of the respective model. \textbf{Middle panels:} Residual sky maps showing the difference between the model median and the catalogue median distance per healpixel. \textbf{Bottom panels:} The 1D distribution of the residuals shown in the middle panels.
}
\label{fig:07}
\end{figure*}
\begin{figure*}[!ht]
\centering
\includegraphics[width=\textwidth]{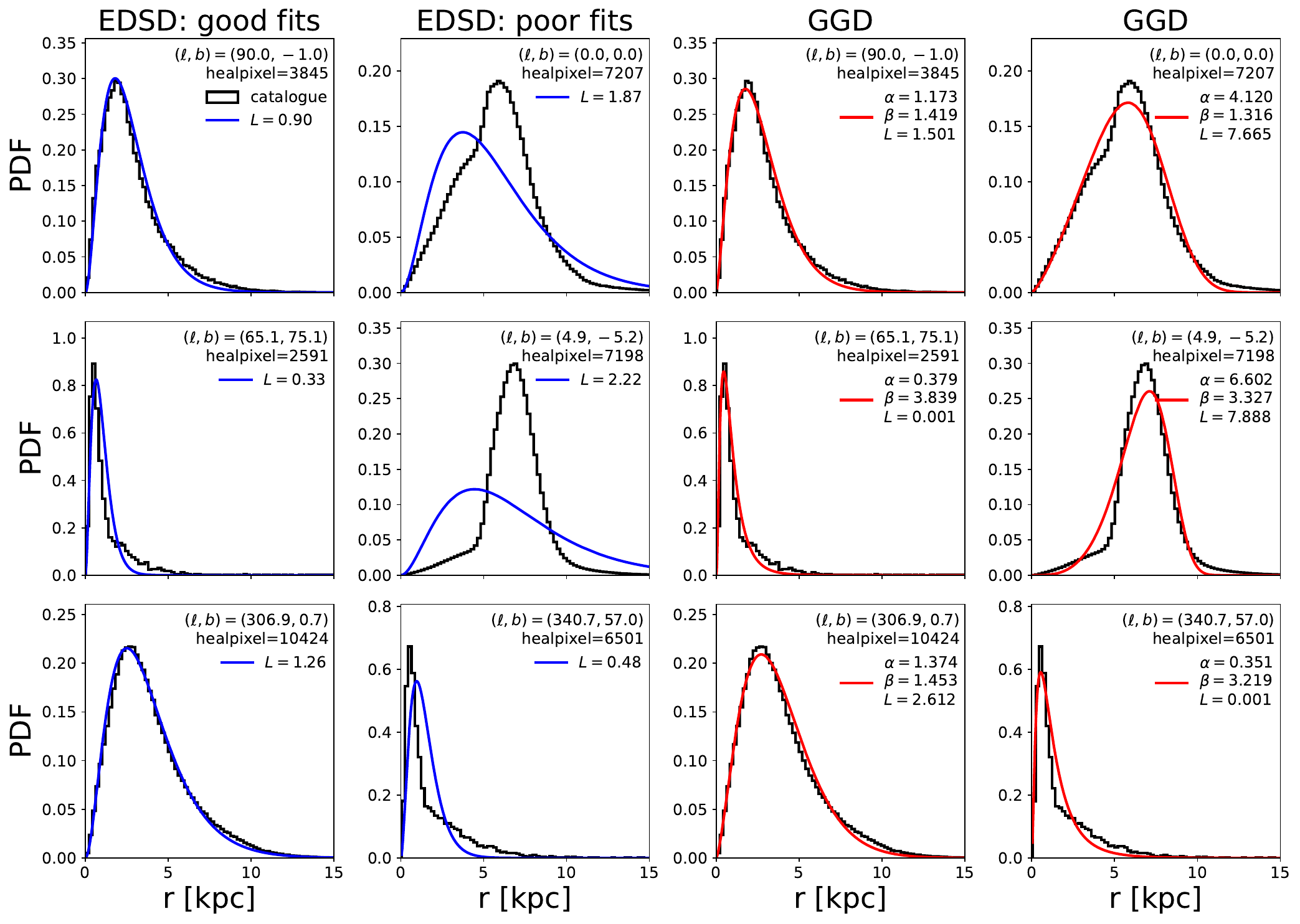}
\caption{
Comparison of the EDSD (left two columns) and GGD (right two columns) fitted to the mock catalogue with the catalogue distance distribution for a few selected healpixels (pre-smoothened version). \textbf{Left two columns (EDSD):} These six panels represent six different healpixels, with their $(\ell, b)$ values are provided in the legend for reference. The left three panels represent scenarios where EDSD provides a good fit to the data and the right three scenarios where the fit is not good. \textbf{Right two columns (GGD):} Same six healpixels, now with the GGD fits and parameters. The GGD fits are much better in cases where the EDSD fits are poor.
}
\label{fig:08}
\end{figure*}
\begin{figure}[!ht]
\centering
\includegraphics[width=\columnwidth]{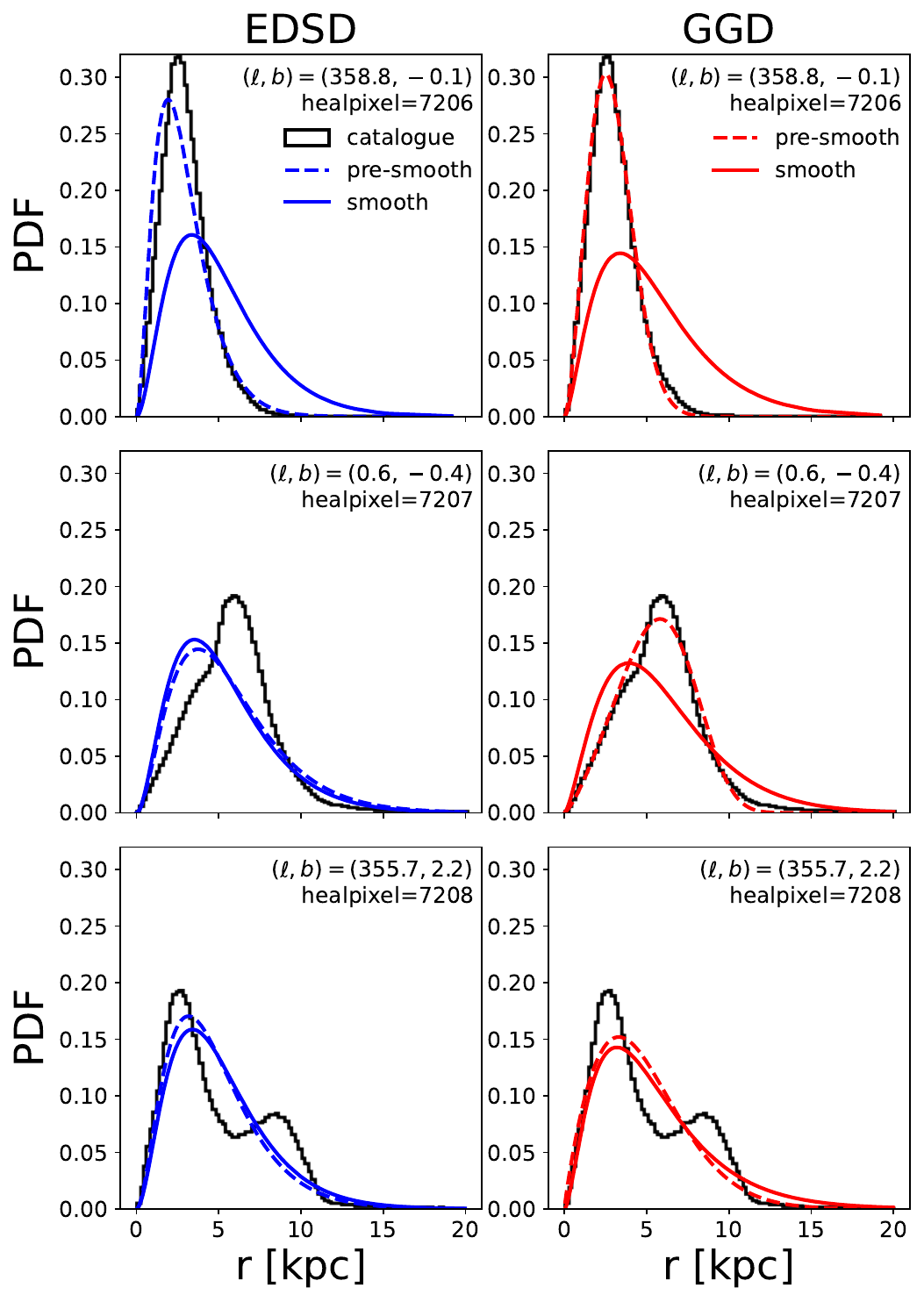}
\caption{
Comparing the EDSD (left column) and GGD (right column) models (both pre- and post-smoothing) fitted to the mock catalogue against the catalogue-based distance distribution. In each column, the three panels show the same three neighbouring healpixels.
}
\label{fig:09}
\end{figure}
\begin{figure*}[!ht]
\centering
\includegraphics[width=\textwidth]{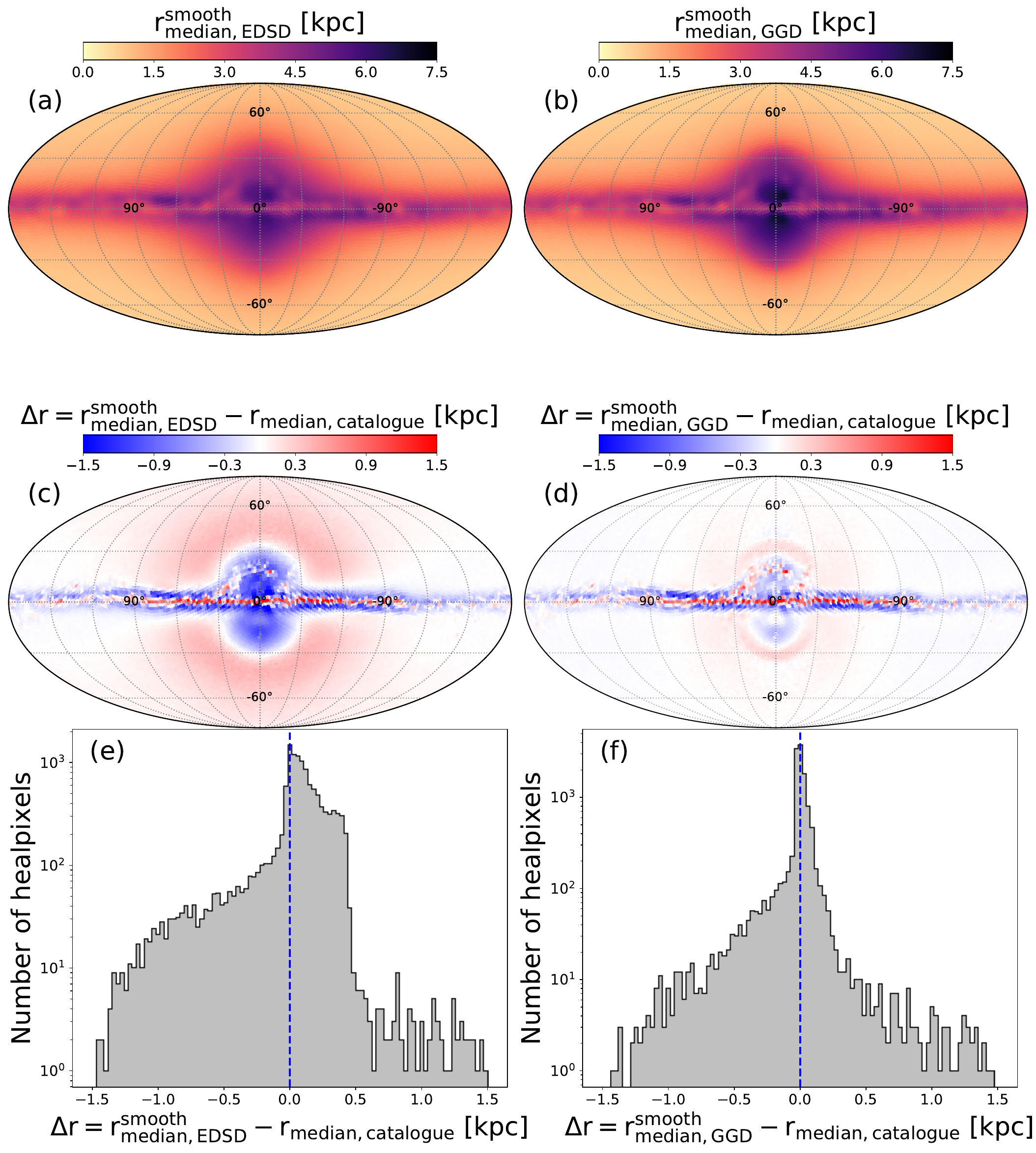}
\caption{
As Fig.~\ref{fig:07}, but after smoothing the fitted models.
}
\label{fig:10}
\end{figure*}
\begin{figure*}[!ht]
\centering
\includegraphics[width=\textwidth]{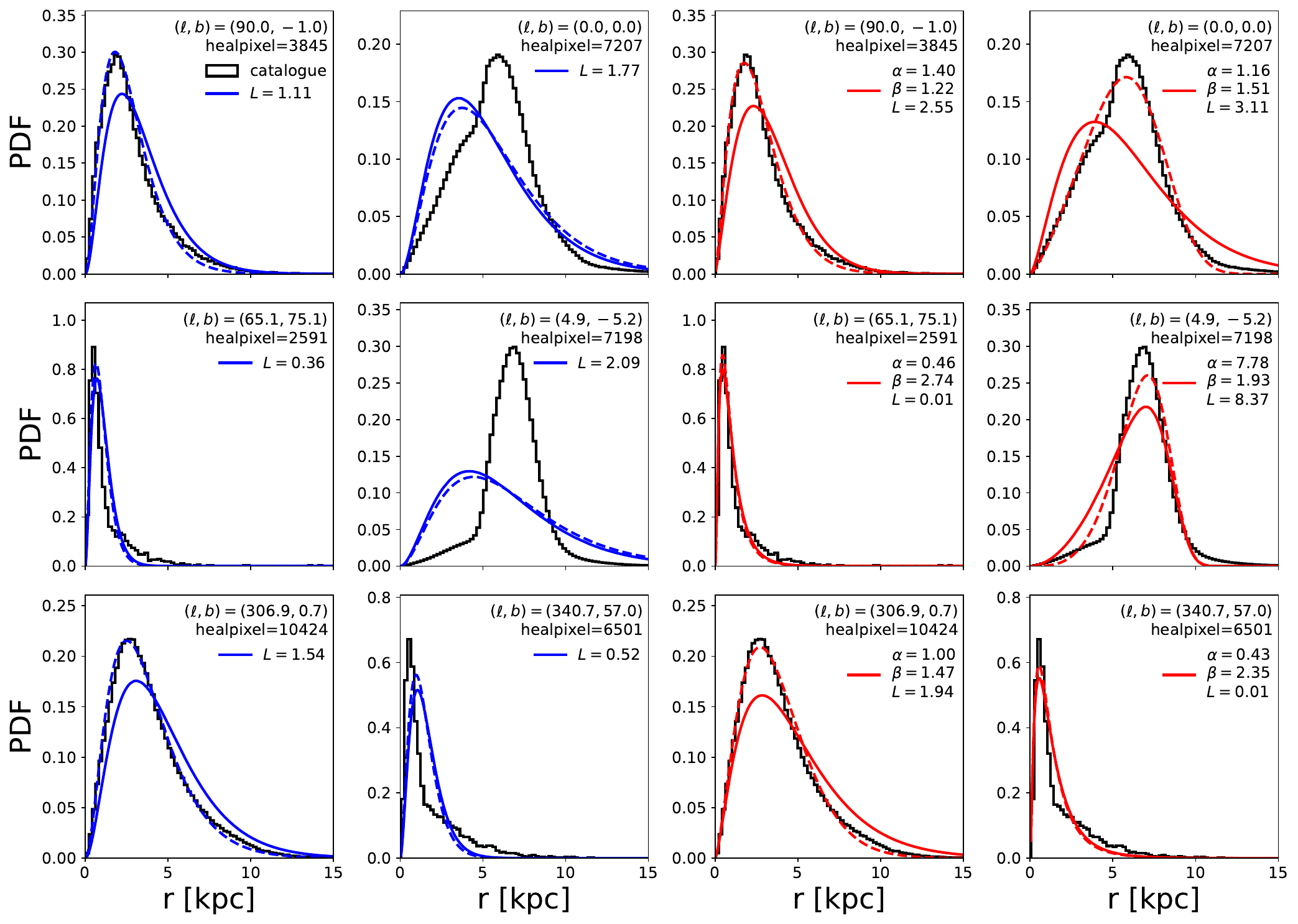}
\caption{
As Fig.~\ref{fig:08}, but after smoothing the fitted model. The curves mean the same as explained in Fig.~\ref{fig:09}.
}
\label{fig:11}
\end{figure*}
\begin{figure*}[p]
\centering
\includegraphics[width=\textwidth]{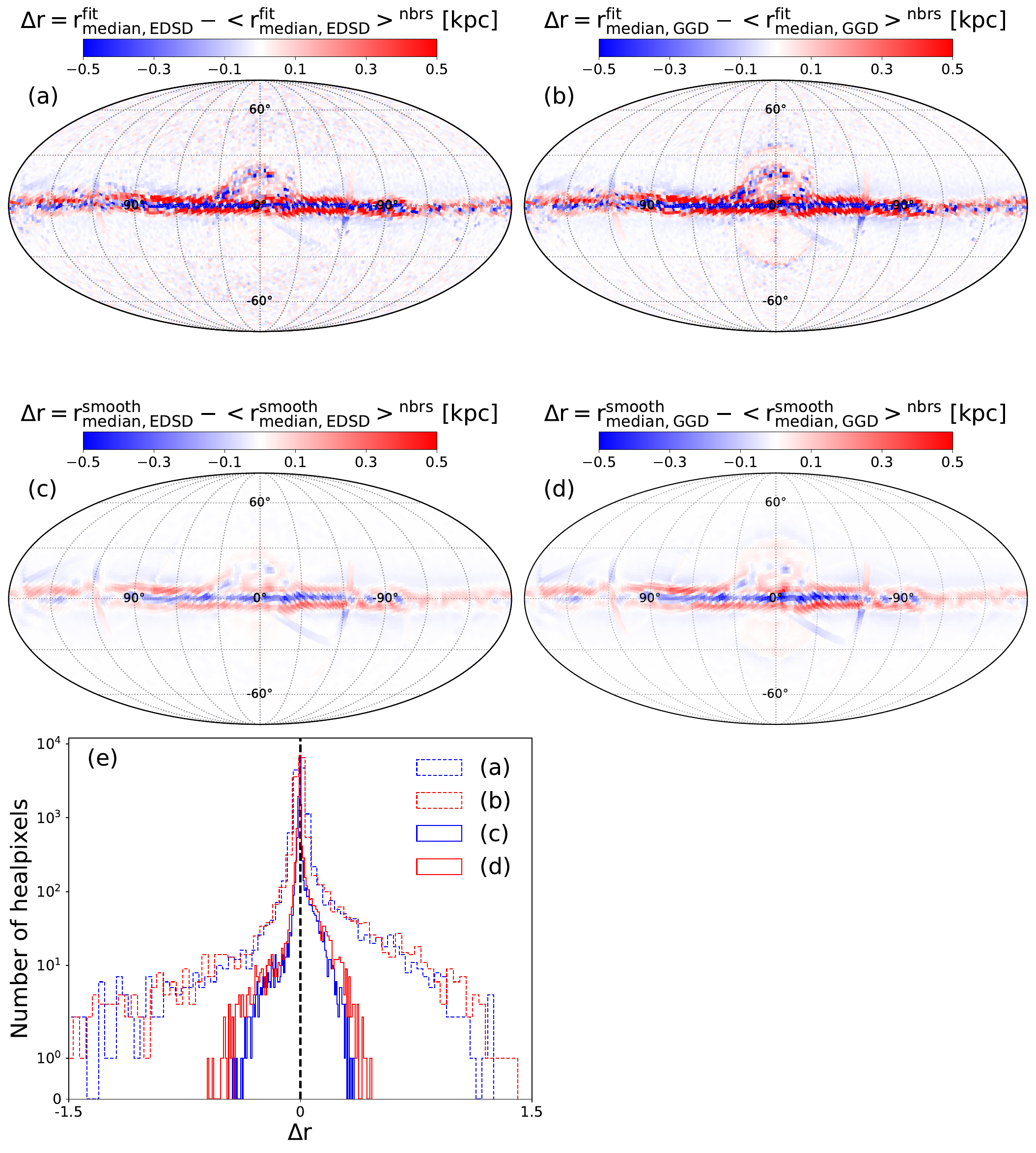}
\caption{
Assessment of spatial discontinuities in the fitted EDSD and GGD models before and after smoothing. 
\textbf{Top panels:} Sky map showing the difference between the median distance from the pre-smoothed model in that healpixel and the average of those medians for the neighbouring (``nbrs'') healpixels.
\textbf{Middle panels:} Same as the top panels but for the smoothed models. \textbf{Bottom panel:} 1D distributions of the residuals from all four cases. 
}
\label{fig:12}
\end{figure*}

We use the \Gaia~DR4 mock catalogue to construct two different distance prior models, namely the exponentially-decreasing space density (EDSD) and the generalized gamma distribution (GGD). Subsection~\ref{subsec:concept} describes the concept of constructing distance priors. The subsequent subsections describe the implementation by describing the specific models used and the fitting method and assessing the fit quality. The concept and procedure is similar to that used in Papers~IV (EDSD) and~V (GGD) except that here we introduce an additional step to make the priors vary more smoothly over the sky (healpixel boundaries).

%-------------------------------------------
%-------------------------------------------
\subsection{Concept}\label{subsec:concept}

We model the distance prior as the probability density function (PDF) $P(r \mid p)$, where $r$ is the heliocentric distance and $p$ represents parameter(s) of the  model that are fit using the mock catalogue. Since the true distance distribution varies as a function of the sky position, one can tessellate the entire mock catalogue into small-sized healpixel regions (roughly speaking ``bin the sky''), and then constrain the parameters $p$ by fitting models to the stellar distance distribution independently in each healpixel (direction $\ell, b$). The resulting prior $P(r \mid p)$ is smooth in distance, but still discontinuous across  healpixel boundaries. This was also a limitation of the prior in Papers V and VI\footnote{Paper~IV used the single-parameter EDSD prior, and this parameter was smoothed via spherical harmonics to give a truly continuous prior over the whole sky. Simply smoothing the parameters of a multi-parameter prior (like the GGD) independently of one another may not result in a prior with the desired properties.}. In the present work we improve on this: after fitting models in each healpixel, we then do a global sky fit over the parameters of these fits to create smoother fits over the sky. Although this does not remove the discontinuities, we will see that it greatly reduces them. This overall concept is shown schematically in Fig.~\ref{fig:05}.

To do the sky smoothing, we require each healpixel area to be of optimal size; 
large enough that each healpixel contains enough stars to fit the prior function, but 
small enough that the resulting priors vary smoothly across the sky. Healpixel level $5$, as used to generate the mock catalogue (Sec.~\ref{sec:GaiaDR4_mock_catalogue}), balances these requirements. This was also used in papers V and VI. In our mock catalogue, the minimum and maximum number of stars across the healpixels are $4510$ (at healpixel=7111, $\ell, b = 218.17\degree, 80.94\degree$), and $10\,331\,686$ (at healpixel=7194, $\ell, b = 1.27\degree, -4.30\degree$) respectively, and the mean number is $145\,917$. 

%-------------------------------------------
%-------------------------------------------
\subsection{Models used to construct the distance priors}\label{subsec:edsd_and_ggd}

We fit two different prior models to the mock catalogue. These  are motivated and described below. 

%-------------------------------------------
\subsubsection{Model~1: EDSD}\label{subsubsec:edsd}

The EDSD (exponentially decreasing space density) function is a well-motivated function for modelling stellar distances in a \Gaia-observed Galaxy (Paper~I). The function is mathematically expressed as
\begin{equation}\label{eq:edsd}
P(r \mid L) =
\begin{cases}
\dfrac{1}{2L^3}\, r^2\,e^{-r/L} & \text{if}\,\, r \geq 0 \\[2mm]
0 & \rm{otherwise}
\end{cases}
\end{equation}
where $L>0$  is the length scale. The $r^2$ term reflects the geometric growth of volume with distance (more stars per distance shell at larger $r$), while the exponential decay $e^{-r/L}$ encodes the falling-off density of observable stars -- both because the Galaxy’s stellar density decreases as a function of $r$ and because \Gaia's limiting magnitude misses fainter (typically more distant) stars. This is, therefore, a rather minimalist prior.

Fig.~\ref{fig:06} provides the graphical illustration of the EDSD function. The scale parameter $L$ sets the characteristic distance scale: decreasing or increasing $L$ shifts the distribution towards smaller or larger distances; it also shifts the amplitude to larger or smaller values, conserving the normalisation. The EDSD function is unimodal with the mode at $r_{\rm mode} = 2L$ The median of the function is $r_{\rm median}\approx 2.674L$ and the mean is $r_{\rm mean}=3L$ (see Appendix~\ref{appendix:EDSD_GGD} for the derivation of these quantities). The function has an exponentially decreasing tail, rather than a sharp cut-off at some large distance, which is important for inferring distances and their uncertainties from arbitrarily small parallaxes (see paper~I).

The advantage of the EDSD model lies in its simple, single-parameter form, which makes it straightforward to fit and easy to interpret.

%-------------------------------------------
\subsubsection{Model~2: GGD}\label{subsubsec:ggd}

Paper~IV introduced the GGD (Generalized Gamma Distribution) function as a prior. It is 
\begin{equation}\label{eq:ggd}
P(r \mid p) =
\begin{cases}
\dfrac{1}{\Gamma\left( \frac{\beta + 1}{\alpha} \right)} \dfrac{\alpha}{L^{\beta+1}} r^{\beta} e^{-(r/L)^{\alpha}}  & \text{if}\,\,r \geq 0\\[3mm]
0 & \rm{otherwise}
\end{cases}
\end{equation}
where $\Gamma()$ is the gamma function, and $\alpha > 0$, $\beta > -1$, and $L > 0$. The scale parameter $L$ is analogous to the EDSD scale length, although because of the other two parameters it cannot be compared to the value in EDSD fits. Parameter $\beta$, the inner slope parameter, controls the behaviour at small distances, since $P\propto r^\beta$ as $r \to 0$: larger $\beta$ suppresses nearby stars more strongly. Parameter $\alpha$, the outer-tail parameter, controls how rapidly the distribution falls at large distances: $\alpha =1$ gives exponential cut-off, $\alpha >1$ steeper cutoff, and $\alpha<1$ shallower cutoff. The EDSD is a special case of the GGD with $\alpha=1$ and $\beta = 2$. 

Fig.~\ref{fig:06} provides the graphical illustration of this function. This function is also unimodal with the peak located at $r_{\rm mode}=L\,(\frac{\beta}{\alpha})^{\frac{1}{\alpha}}$ for $\beta>0$ and 0 otherwise, median at $r_{\rm median} = L\,[\Gamma^{-1}(k, 0.5)]^{1/ \alpha}$ where $k = \frac{\beta + 1}{\alpha}$, mean $r_{\rm mean} = \frac{L\, \Gamma(\frac{\beta + 2}{ \alpha})}{ \Gamma(\frac{\beta + 1}{\alpha})}$, and like the EDSD has an exponentially decreasing tail to larger distances (see Appendix~\ref{appendix:EDSD_GGD} for the derivation of these quantities). It is important to highlight that GGD has a parameter degeneracy, that is, different combinations of ($\alpha, \beta, L$) can produce nearly identical density curves.

The GGD model offers greater flexibility than the EDSD in modelling complex distance distributions, owing to its three free parameters compared to the single parameter of the EDSD. This is demonstrated below.

%-------------------------------------------
%-------------------------------------------
\subsection{Fitting the EDSD and GGD models to\\ the mock-catalogue distances}\label{subsec:fitting}

For each healpixel in the mock catalogue, we fit the EDSD (Eq.~\ref{eq:edsd}) and GGD (Eq.~\ref{eq:ggd}) models independently to its distance distribution, constraining the parameter $L$ for the EDSD and the parameter tuple $(\alpha, \beta, L)$ for the GGD. Both models are fitted using maximum likelihood estimation (MLE). For the EDSD, the MLE solution for $L$ has an analytic expression, $L = \bar{r}/3$, where $\bar{r}$ is the mean of stellar distance distribution in that healpixel, and so no numerical optimisation is required. For the GGD, we perform numerical MLE with parameter bounds $\alpha \in [0.001, 20]$, $\beta \in [-0.999, 20]$, and $L \in [0.001, 50]$; these bounds are consistent with the analytical bounds previously noted in Eq.~\ref{eq:ggd}. During the fitting of EDSD and GGD models in a given healpixel, we omit stars at the distance beyond the peak where the stellar density falls below $5\%$ of the peak value. This ensures that the fitted parameters capture the bulk of the stellar population within about $15$~kpc of the Sun\footnote{\Gaia\ parallaxes won't usefully constrain distances much beyond this anyway.}, while preventing the fit from being biased by the sparse population of stars at very large distances (see Fig.~\ref{fig:03}g).

This fitting procedure yields $12\,288$ values for both the EDSD parameter $(L)$ and the GGD parameters $(\alpha, \beta, L)$, one for each healpixel.

Fig.~\ref{fig:07} compares the fitted EDSD and GGD models to the catalogue distance distributions for all $12\,288$ healpixels. The top two panels show all-sky maps of the median distance of the fitted models, both of which are qualitatively consistent with Fig.~\ref{fig:03}b, implying that the fitting procedure performs reasonably well across the sky. The middle two panels show residual sky maps of the difference between the median distance of the fitted models and that of the catalogue, and indicates that the GGD provides a better fit than the EDSD per-healpixel across the sky. The bottom panels show the distribution of these residuals, with EDSD and GGD exhibiting residuals of $\lesssim 1\kpc$ and $\lesssim 0.5\kpc$, respectively, confirming that the GGD provides a better fit overall.

Fig.~\ref{fig:08} shows the distance distributions and fitted models for a selection of example healpixels. Comparing the left two columns (EDSD) with the right two columns (GGD), it is evident that the GGD consistently provides a better fit, owing to the additional flexibility offered by its three free parameters.

%-------------------------------------------
%-------------------------------------------
\subsection{Smoothing the fitted models}\label{subsec:smoothing}

The above distance prior maps could in principle serve as our final result (and this is what we used as the GGD prior in paper~V), but we now improve on them. We do this because a closer inspection of Figs.~\ref{fig:07}a and b reveals discontinuities between neighbouring healpixels, particularly in regions transitioning from the disk to the halo, a consequence of each healpixel having been fitted independently. 

To reduce these discontinuities, we now smooth the fitted models, and we do this by smoothing the distributions explicitly rather than smoothing their underlying parameters. This is because smoothing each of the three parameters independently across the sky will not necessarily produce smooth distributions across the sky.

The smoothing is done as follows. For a given healpixel, we evaluate the EDSD and GGD models on a logarithmic distance grid of $100$ points spanning $r=[0.01, 30]\kpc$. At each distance grid point, a Gaussian smoothing kernel with a full width half maximum of $5^\circ$ is applied across all healpixels simultaneously, effectively blending the model values of each healpixel with those of the surrounding healpixels at the same distance\footnote{This kernel size is chosen to be slightly larger than the healpixel size of $3.4\deg$ (see Sec.~\ref{sec:GaiaDR4_mock_catalogue}), to ensure the averaging removes sharp discontinuities while preserving the large-scale structure of the distance priors across the sky.}. Performing this smoothing across all distance grid points yields a new smoothed PDF in each healpixel. We then re-fit both the EDSD and GDD models. During this re-fitting, same bounds on the parameters are applied as above, except for $L$ in the GGD model, for which we now set a lower bound of $0.01\kpc$ to ensure better convergence. Fig.~\ref{fig:09} demonstrates this smoothing procedure for selected neighbouring healpixels. Each panel shows the catalogue distance distribution along with the fitted models before and after smoothing. The pre-smoothed PDFs are a better fit to the catalogue distance distribution, but they show abrupt jumps between neighbouring healpixels. The smoothed PDFs, on the other hand, sacrifice some fitting accuracy within individual healpixels but ensure a more gradually gradually varying prior across the sky. 

Overall, this smoothing procedure produces updated fit parameters for each of the $12\,288$ healpixels for EDSD $(L)$ and GGD $(\alpha, \beta, L)$. 

Fig.~\ref{fig:10} compares the smoothened EDSD and GGD models against the mock catalogue. Similar to Fig.~\ref{fig:07}, the top two panels show all-sky maps of the median distance of the smoothed-fitted models, both of which are qualitatively consistent with Fig.~\ref{fig:03}b, implying that the smoothing procedure performs reasonably well across the sky. A closer inspection reveals the discontinuities have been suppressed. Compared to Fig.~\ref{fig:07}, this figure reveals larger residuals, with the EDSD and GGD exhibiting residuals of $\lesssim 1.5\kpc$ and $\lesssim 1.\kpc$. This is the price we pay: (pre-smoothed) fitted models perform well in individual healpixels but exhibit spatial discontinuities, while smoothed-fitted models provide spatial continuity but at the cost of slightly larger residuals in individual healpixels.

Fig.~\ref{fig:11} compares the smoothened models, the originally fitted models, and the catalogue distribution, using the same healpixel examples as in Fig.~\ref{fig:08}. Appendix~\ref{appendix:poor_distance_prior_fits} shows more examples of such healpixel comparisons\footnote{In a future contribution, we plan to address these cases -- where both EDSD and GGD do not provide good fits -- by modelling the distance distribution via mixture models, which will offer greater flexibility in capturing complex and/or multi-modal distributions.}. 

Fig.~\ref{fig:12} assesses the spatial discontinuities in the fitted models before and after smoothing by showing how different the median of the fitted model is in a healpixel to the average value in its N neighbours. The clear narrowing of these residual distributions after smoothing -- for both the EDSD and GGD models -- confirms that the smoothing procedure has reduced discontinuities between neighbouring healpixels, ensuring a more spatially smoother prior across the sky.

% All panels made by CBJ with ~/cur/celestial_mechanics/parallax/gdr4_distances_velocities/make_velocity_prior/analyse_velocity_prior.R 
\begin{figure*}[!ht]
\begin{center}
  \includegraphics[width=0.49\textwidth, angle=0]{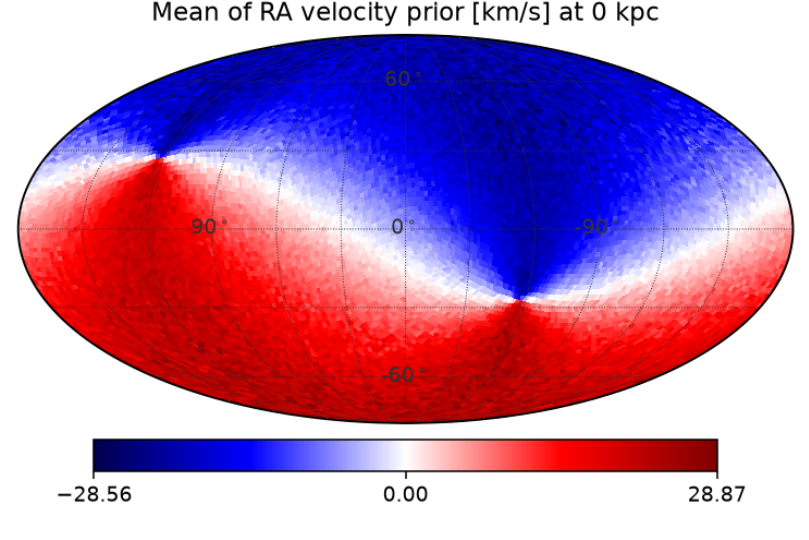}
  \includegraphics[width=0.49\textwidth, angle=0]{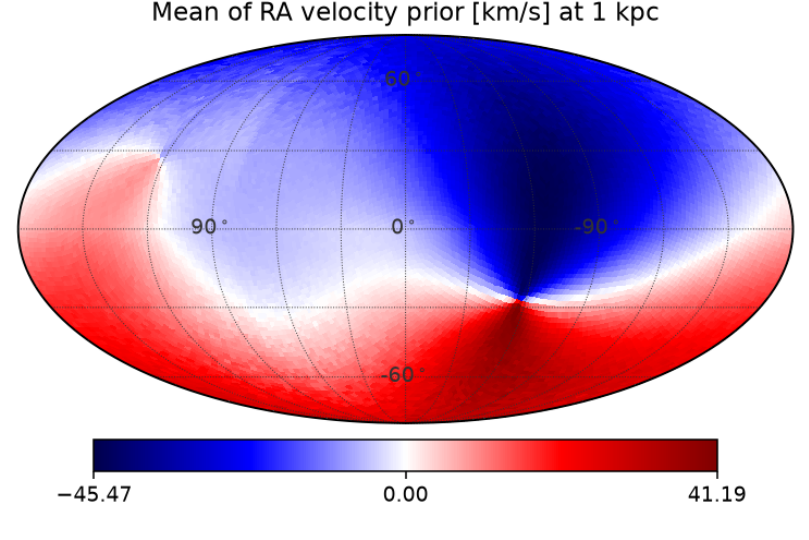}
  \includegraphics[width=0.49\textwidth, angle=0]{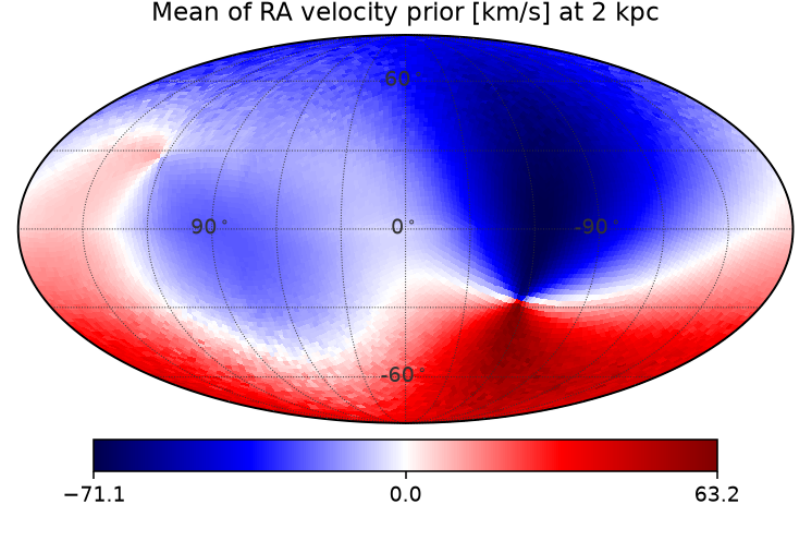}
  \includegraphics[width=0.49\textwidth, angle=0]{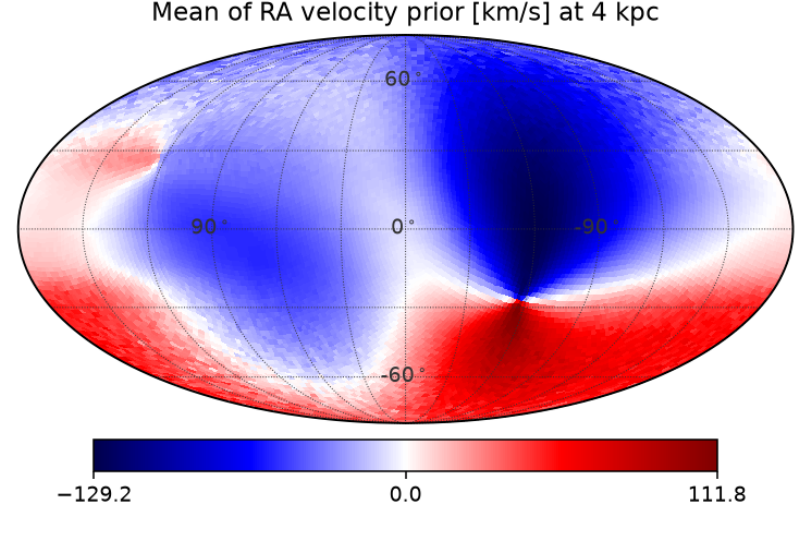}
  \includegraphics[width=0.49\textwidth, angle=0]{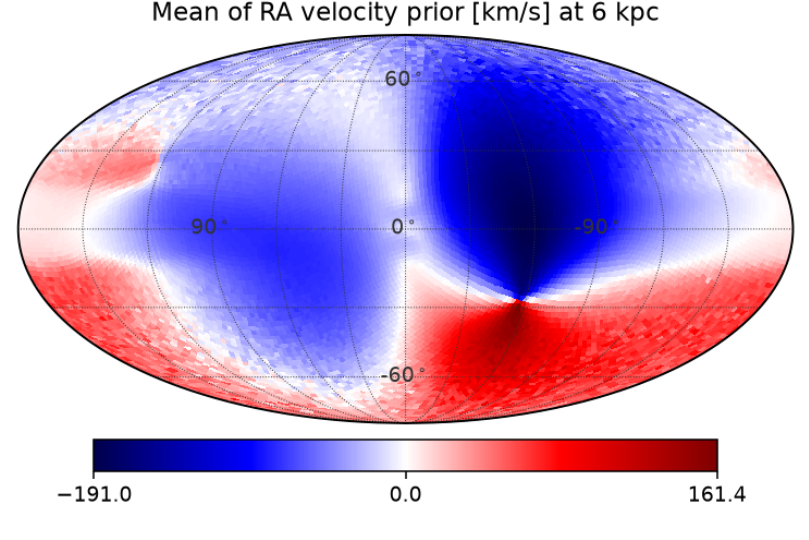}
  \includegraphics[width=0.49\textwidth, angle=0]{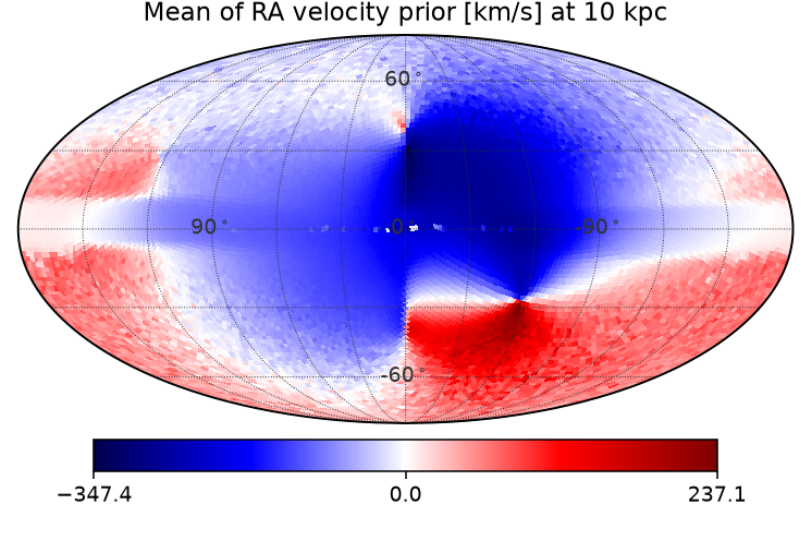}
  \caption{Variation of the mean of the right ascension component of the velocity prior, \vra, over the Galactic sky at six different distances. In each distance slice the colour bar covers the full range of velocities plotted and is different for each slice.
\label{fig:velrameanprior_skyplot}}
\end{center}
\end{figure*}

% All panels made by CBJ with ~/cur/celestial_mechanics/parallax/gdr4_distances_velocities/make_velocity_prior/analyse_velocity_prior.R 
\begin{figure*}[!ht]
\begin{center}
  \includegraphics[width=0.49\textwidth, angle=0]{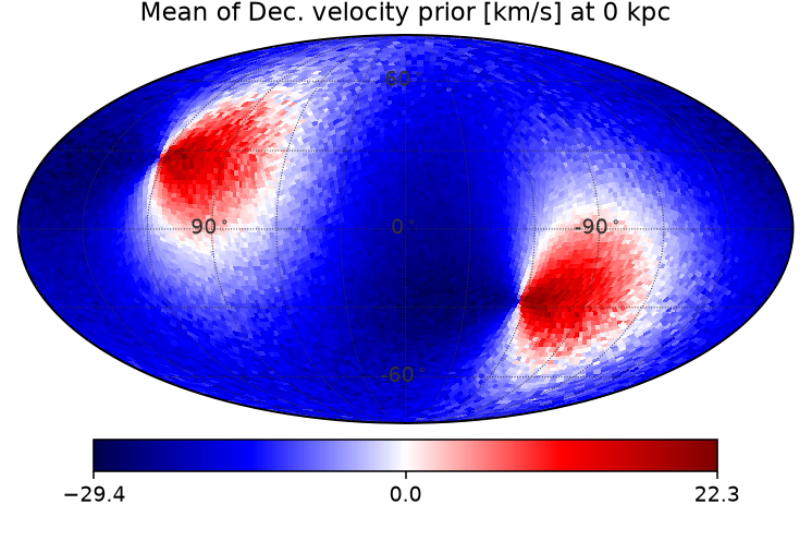}
  \includegraphics[width=0.49\textwidth, angle=0]{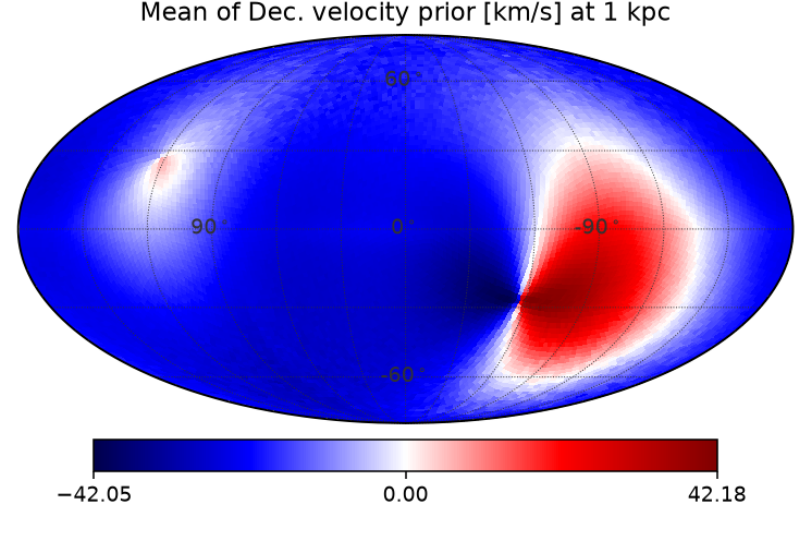}
  \includegraphics[width=0.49\textwidth, angle=0]{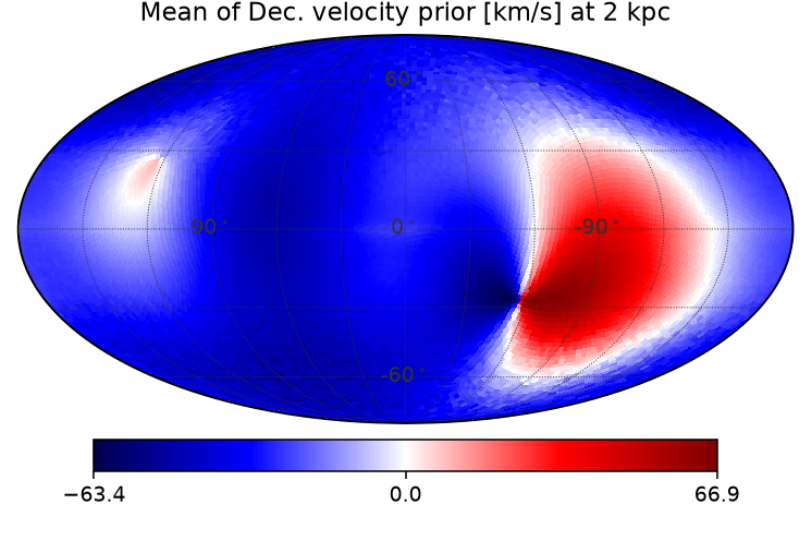}
  \includegraphics[width=0.49\textwidth, angle=0]{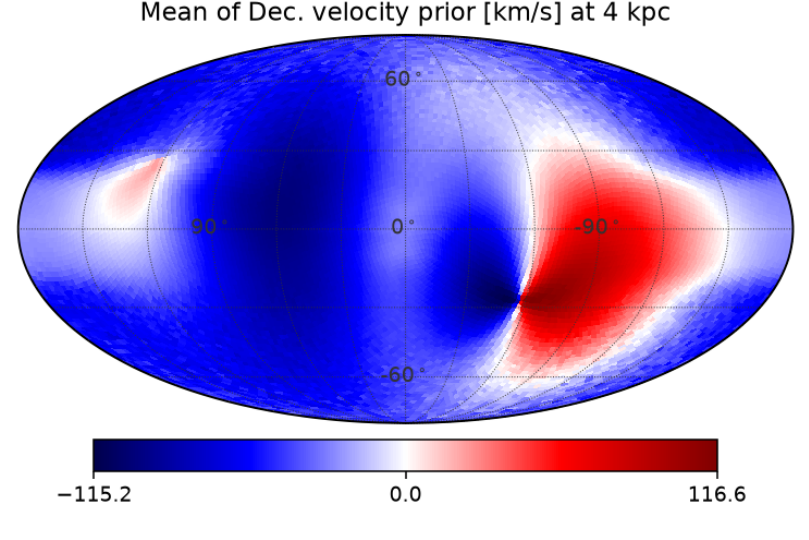}
  \includegraphics[width=0.49\textwidth, angle=0]{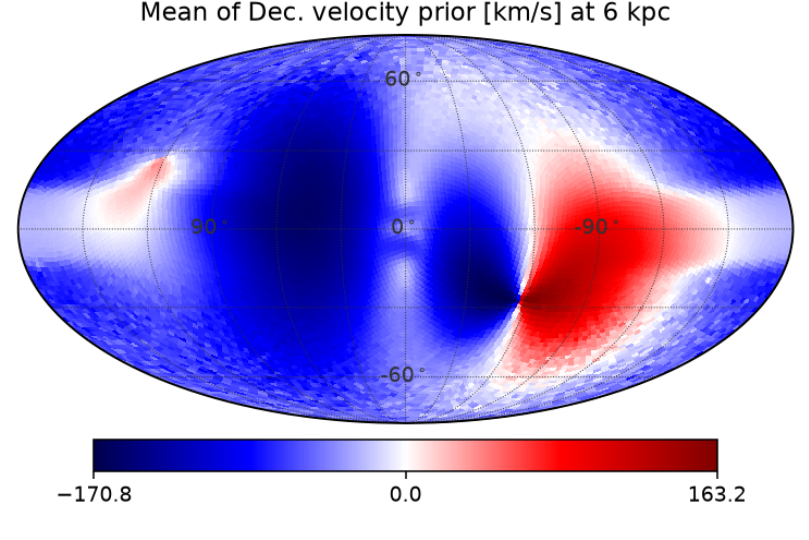}
  \includegraphics[width=0.49\textwidth, angle=0]{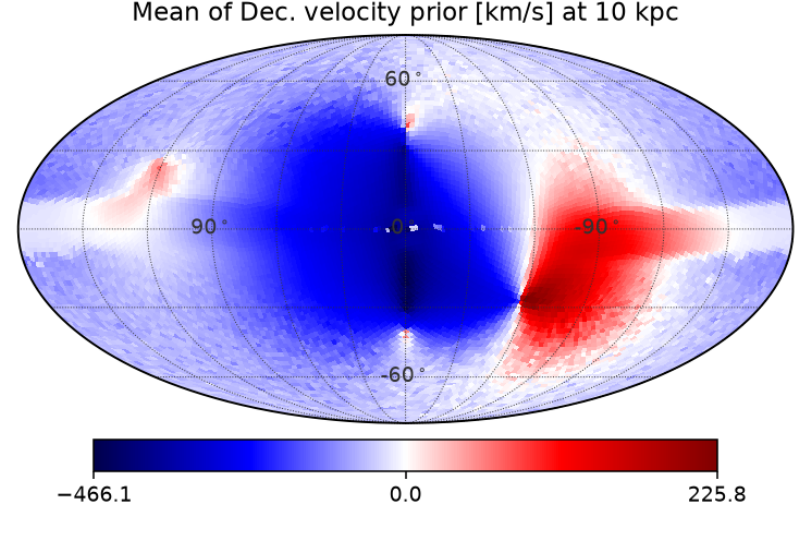}
  \caption{Variation of the mean of the declination component of the velocity prior, \vdec, over the Galactic sky at six different distances. In each distance slice the colour bar covers the full range of velocities plotted and is different for each slice.
\label{fig:veldecmeanprior_skyplot}}
\end{center}
\end{figure*}

%-------------------------------------------
%-------------------------------------------
%-------------------------------------------
%-------------------------------------------
\section{Constructing the transverse velocity priors from the Gaia~DR4 mock catalogue}\label{sec:velocity_prior}

The three-dimensional joint distance--velocity prior can be written $P(\vra,\vdec,r \mid p)$, where 
\vra\ and \vdec\ are the velocities in right ascension and declination respectively, and 
$p$ again indicates a dependency on direction via the healpixel number. This prior can be factorized without loss of generality into a product of the one-dimensional distance prior $P(r \mid p)$ (section~\ref{sec:distance_prior}) and a two-dimensional velocity prior $P(\vra,\vdec \mid r,p)$ conditioned on distance.
We construct this velocity prior here from the mock catalogue, using the same method (and parameter settings) as described in Paper~VI.
%\cite{2023AJ....166..269B}.

In brief, the fitting procedure is as follows. For a given healpixel, we divide the stars in the mock catalogue into a sequence of discrete, contiguous distance shells. Using all the stars in a given shell, we fit a two-dimensional Gaussian distribution to the two transverse velocity components, \vra\ and \vdec. Having done this for all distance shells, we then fit smoothing splines to the means, standard deviations, and correlation coefficients of those Gaussian as a function of distance. From the resulting five smoothing splines we can compute the five parameters of the 2D Gaussian velocity prior at any distance.

Recall from Sec.~\ref{sec:GaiaDR4_mock_catalogue} that the mock catalogue only includes stars that are brighter than the 99.8th percentile of the G-magnitude distribution in \Gaia~DR4 in each healpixel. So the fitted prior also reflects this magnitude limit.

The set of distance shells is not the same for all healpixels, but instead adapts according to the stars' distance distribution along the line-of-sight in the mock catalogue. This ensures both that there are at least 200 stars in each shell for fitting the Gaussians and that the spline knots occur where needed. The spline fit is an extrapolation beyond the upper limit of the last shell, which varies between 3.457\kpc\ and 15.292\kpc\ depending on the healpixel. In practical applications, the distance prior from section~\ref{sec:distance_prior} will normally suppress the posterior at such large distances, but users should nonetheless be aware of these limits (they can be found in the online supplement). 

The resulting velocity prior is quite similar to the one described in Paper~VI that was fitted using the \Gaia~DR3 mock catalogue of \cite{2020PASP..132g4501R}. Figs.~\ref{fig:velrameanprior_skyplot} and~\ref{fig:veldecmeanprior_skyplot} show how the magnitude of the mean of the two components of the velocity prior varies over the sky for several distance slices.  These plots show the imprint of the equatorial coordinate system in which the velocities are expressed: Although the mean magnitude and direction of stellar velocities vary smoothly across the sky at the equatorial poles ($(\glon, \glat) = (122.9\degree, +27.1\degree)$ and $(302.9\degree, -27.1\degree)$), their projections onto right ascension and declination do not. (We see something similar in panels (c) and (d) for Figure~\ref{fig:03} for the proper motions.)
The plots for the mean of the total velocity barely show this artefact, and are very similar to those for the GDR3 mock catalogue shown in Figure 4 of Paper~VI.  
% More comment here?

%-------------------------------------------
%-------------------------------------------
%-------------------------------------------
%-------------------------------------------
\section{Summary}\label{sec:summary}

We have presented a new realistic \Gaia~DR4 mock catalogue, which is publicly available online (see Sec.~\ref{sec:GaiaDR4_mock_catalogue} for details).

Furthermore, we have used this mock catalogue to construct all-sky distance and transverse velocity priors, which are also available online (see Secs.~\ref{sec:distance_prior} and \ref{sec:velocity_prior} for details).

We use these priors in an upcoming study (Bailer-Jones \& Malhan, in preparation) to compute geometric and kinegeometric distances to Gaia stars using the real \Gaia~DR4 data.  

%-------------------------------------------
%-------------------------------------------
%-------------------------------------------
%-------------------------------------------
\section{Acknowledgements}

We thank René Andrae for helpful suggestions.

KM declares the use of generative AI in the research and writing process. Specifically, \texttt{Claude Sonnet 5} and \texttt{GPT-5.6 Luna} were used for code generation and optimisation, as well as for revising the language and grammar of the manuscript.

We thank the German space agency DLR for supporting this project under grant 50\,QG\,2605. 

This work has made use of data from the European Space Agency (ESA) mission Gaia (https://www.cosmos.esa.int/gaia), processed by the Gaia Data Processing and Analysis Consortium (DPAC, https://www.cosmos.esa.int/web/gaia/dpac/consortium). Funding for the DPAC has been provided by national institutions, in particular the institutions participating in the Gaia Multilateral Agreement.

%-------------------------------------------
%-------------------------------------------
%-------------------------------------------
%-------------------------------------------
\appendix

%-------------------------------------------
%-------------------------------------------
%-------------------------------------------
%-------------------------------------------
\section{EDSD and GGD: Mean, median, and mode}\label{appendix:EDSD_GGD}

We derive formulae for mean, median, and mode of EDSD and GGD functions as follows; for reference and further reading, see e.g., \cite{10.1214/aoms/1177704481, johnson1994continuous}.

%-------------------------------------------
%-------------------------------------------
\subsection{EDSD}

$\bullet$ To compute $r_{\rm mode}$, one requires to find that value of $r$ that maximises $P(r)$. This is obtained by setting $dP/dr=0$, which gives:

\begin{equation*}
    \frac{d}{dr}\!\left[r^2\, e^{-r/L}\right]
    = r\!\left(2 - \frac{r}{L}\right) = 0
\end{equation*}
For the above equation, its non-zero solution is $ \boxed{r_{\rm mode} = 2L}$.

$\bullet$ To compute $r_{\rm mean}$, one requires to perform the integration $\int_0^\infty P(r)dr$, which gives:

\begin{equation*}
    \langle r \rangle
    = \frac{1}{2L^3}\int_0^\infty r^3\, e^{-r/L}\, dr
\end{equation*}
Applying the standard Gamma result $\displaystyle\int_0^\infty r^n e^{-r/L}\,dr = n!\,L^{n+1}$ with $n = 3$, we get

\begin{equation}
    \langle r \rangle
    = \frac{1}{2L^3} \cdot 3!\, L^{4}
    = \frac{6L^4}{2L^3}
\end{equation}
This gives $ \boxed{r_{\rm mean} = 3L}$.

$\bullet$ The $r_{\rm median}$ is the value of $r$ such that half the probability area lies below it: $\int_0^{r_{\rm median}} p(r)\, dr = \frac{1}{2}$. For this, we first require to consider CDF of the EDSD. From the derivation via integration by parts, the CDF of the EDSD is:

\begin{equation*}
    F(r) = 1 - e^{-r/L}\!\left(1 + \frac{r}{L} + \frac{r^2}{2L^2}\right)
\end{equation*}

Setting $F(r_{\rm median}) = \frac{1}{2}$ gives:

\begin{equation}
    e^{-x}\!\left(1 + x + \frac{x^2}{2}\right) = \frac{1}{2}
    \label{eq:transcendental}
\end{equation}

where $x = r_{\rm median}/L$. The above is a transcendental equation, as it mixes a polynomial in $x$ with an exponential in $x$. This can not be solved analytically, and only numerically, which gives $\boxed{r_{\rm median} \approx 2.674 L}$.

%-------------------------------------------
%-------------------------------------------
\subsection{GGD}

$\bullet$ To compute $r_{\rm mode}$, one requires to find that value of $r$ that maximises $P(r)$. This is obtained by setting $dP/dr=0$, which gives:

\begin{equation*}
    \frac{d}{dr}\!\left[r^{\beta}\, e^{-(r/L)^{\alpha}}\right]
    = r^{\beta-1}\, e^{-(r/L)^{\alpha}} \left(\beta - \alpha\left(\frac{r}{L}\right)^{\alpha}\right) = 0
\end{equation*}

For $\beta > 0$, the non-zero solution gives:

\begin{equation*}
    \beta = \alpha \left(\frac{r}{L}\right)^{\alpha}
    \quad \Rightarrow \quad
    \boxed{r_{\rm mode} = L\left(\frac{\beta}{\alpha}\right)^{1/\alpha}}
\end{equation*}

One can verify that for $\alpha=1$, $\beta=2$ (i.e., EDSD), this reduces to $r_{\rm mode} = 2L$, as expected. For $\beta \leq 0$, the distribution is monotonically decreasing and $r_{\rm mode} = 0$.

$\bullet$ To compute $r_{\rm mean}$, one requires to perform the integration $\langle r \rangle = \int_0^\infty r\, P(r)\, dr$, which gives:

\begin{equation*}
    \langle r \rangle
    = \frac{\alpha}{L^{\beta+1}\,\Gamma\!\left(\frac{\beta+1}{\alpha}\right)}
    \int_0^\infty r^{\beta+1}\, e^{-(r/L)^{\alpha}}\, dr
\end{equation*}

Substituting $u = (r/L)^{\alpha}$, so that $r = L\,u^{1/\alpha}$ and $dr = \frac{L}{\alpha}\,u^{1/\alpha - 1}\,du$, the integral becomes:

\begin{equation*}
    \int_0^\infty r^{\beta+1}\, e^{-(r/L)^{\alpha}}\, dr
    = \frac{L^{\beta+2}}{\alpha}\int_0^\infty u^{\frac{\beta+2}{\alpha}-1} e^{-u}\, du
    = \frac{L^{\beta+2}}{\alpha}\,\Gamma\!\left(\frac{\beta+2}{\alpha}\right)
\end{equation*}

Substituting back gives:

\begin{equation}
    \boxed{r_{\rm mean} = \frac{L\,\Gamma\!\left(\dfrac{\beta+2}{\alpha}\right)}{\Gamma\!\left(\dfrac{\beta+1}{\alpha}\right)}}
\end{equation}

One can verify that for $\alpha=1$, $\beta=2$ (i.e., EDSD), this reduces to $r_{\rm mean} = L\,\Gamma(4)/\Gamma(3) = 6L/2 = 3L$, as expected.

$\bullet$ The $r_{\rm median}$ is the value of $r$ such that half the probability area lies below it: $\int_0^{r_{\rm median}} P(r)\, dr = \frac{1}{2}$. For this, we first require to consider CDF of GGD, which is:

\begin{equation*}
    F(r) = \frac{\gamma\!\left(\dfrac{\beta+1}{\alpha},\, \left(\dfrac{r}{L}\right)^{\alpha}\right)}{\Gamma\!\left(\dfrac{\beta+1}{\alpha}\right)}
\end{equation*}

where $\gamma(., .)$ is the lower incomplete gamma function. Setting $F(r_{\rm median}) = \frac{1}{2}$ and letting $k = \frac{\beta+1}{\alpha}$:

\begin{equation}
    \gamma\!\left(k,\, \left(\frac{r_{\rm median}}{L}\right)^{\alpha}\right) = \frac{1}{2}\,\Gamma(k)
\end{equation}

This equation cannot be solved analytically. Defining the regularised incomplete gamma function $P(k, x) = \gamma(k,x)/\Gamma(k)$, one solves numerically for $x_{1/2}$ such that $P(k, x_{1/2}) = \frac{1}{2}$, i.e., $x_{1/2} = P^{-1}(k, 0.5)$, giving:

\begin{equation}
    \boxed{r_{\rm median} = L\,\left[P^{-1}\!\left(k,\, 0.5\right)\right]^{1/\alpha}, \quad k = \frac{\beta+1}{\alpha}}
\end{equation}

One can verify that for $\alpha=1$, $\beta=2$ (i.e., EDSD), this reduces to Eq.~\ref{eq:transcendental}, as expected.

%-------------------------------------------
%-------------------------------------------
%-------------------------------------------
%-------------------------------------------
\section{Distance Prior fits (a few more examples)}\label{appendix:poor_distance_prior_fits}

\begin{figure}[!ht]
\centering
\includegraphics[width=\columnwidth]{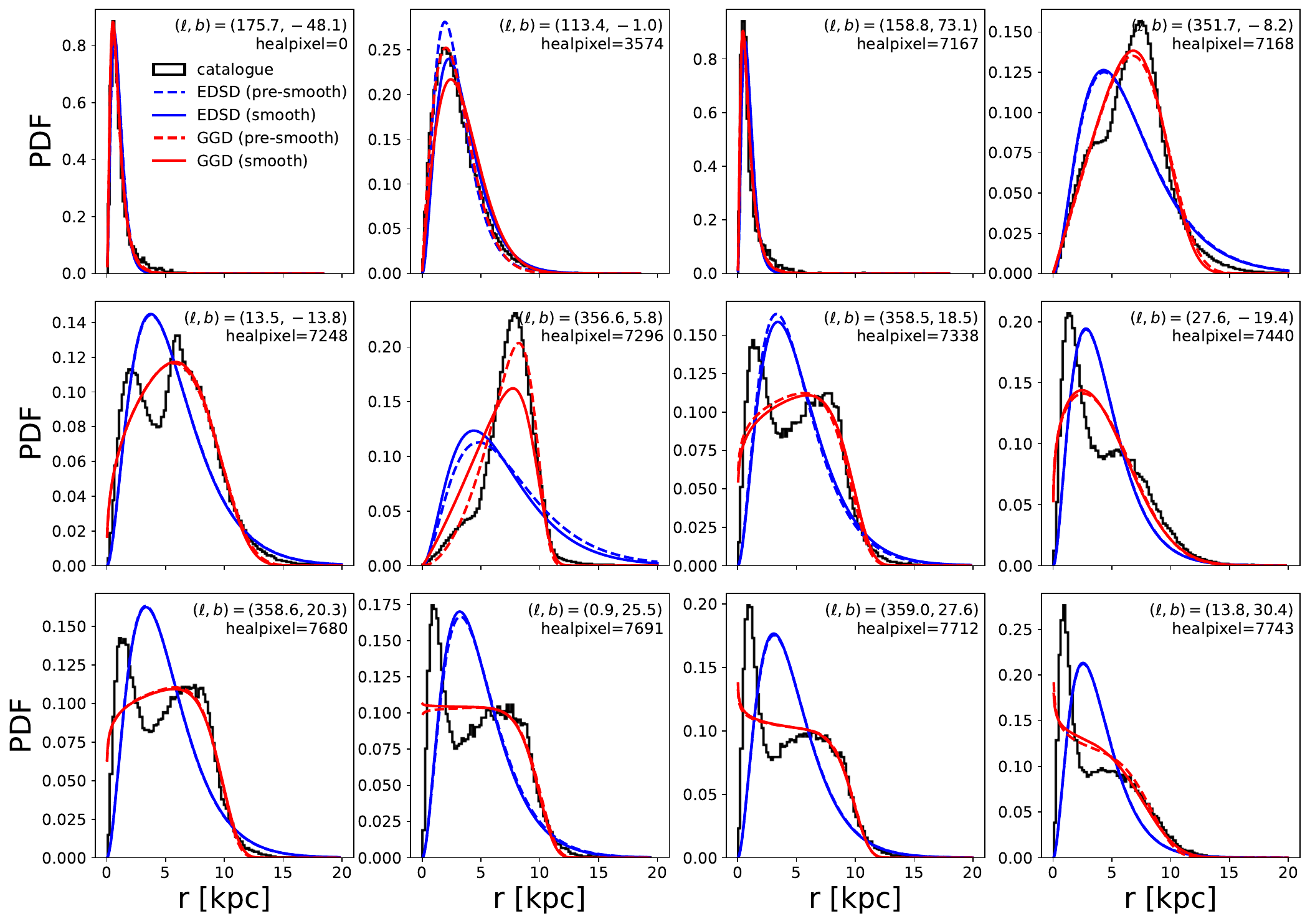}
\caption{
Same as Fig.~\ref{fig:11}, but showing different healpixels.
}
\label{fig:appendix}
\end{figure}
Fig.~\ref{fig:appendix} in Appendix~\ref{appendix:poor_distance_prior_fits} shows additional healpixel examples, highlighting a variety of shapes that distance distributions (from mock catalogue) takes. This is to illustrate that -- while EDSD and GGD models perform well for majority of healpixels, there remain a few cases ($<10\%$ of all healpixels) where these models fail to provide a good approximation to the mock catalogue distance distribution. These rare case healpixels are predominantly found in regions of complex stellar density structure, such as the inner disk and bulge. 

\bibliography{ref1}
\bibliographystyle{aasjournalv7}
%%%%%%%%%%%%%%%%%%%%%%%%%%%%%%%%%%%%%%%%%%%%%%%%%%

\end{document}